\documentclass[12pt]{article}
\usepackage{amsmath}
\usepackage{amsfonts}
\usepackage{amssymb}
\usepackage{upgreek}
\usepackage{makeidx}
\usepackage[utf8]{inputenc}
\usepackage[english]{babel}
\usepackage[square,numbers,sort&compress]{natbib}
\usepackage{graphicx}
\usepackage{lmodern}
\usepackage{color}
\usepackage{tabto}
\usepackage{bm}
\usepackage{float}
\usepackage{fancyhdr}
\usepackage{multirow}
\usepackage{braket}
\usepackage[a4paper, total={6.5in, 9.5in}]{geometry}
\usepackage{geometry}
\usepackage{setspace}
\usepackage{siunitx}
\usepackage{pdfpages}
\usepackage[inkscapelatex=false]{svg}
\usepackage[labelfont=bf]{caption}
\author{}
\usepackage{color}
\usepackage[hidelinks]{hyperref}
\numberwithin{equation}{section}
\usepackage{caption}
\usepackage{subcaption} 
\usepackage{authblk}
\usepackage{multicol}
\usepackage{isotope}
\usepackage{subcaption}
\usepackage{stackengine}

\title{\large \textbf{Nuclear spin concentration inference with NV centers using deep learning}}

\author[1]{\small Ariel Smooha}
\author[2]{\small Jitender Kumar}
\author[1,*]{\small Amit Finkler}

\affil[1]{\footnotesize Department of Chemical and Biological Physics, Weizmann Institute of Science, 7610001 Rehovot, Israel}
\affil[2]{\footnotesize Department of Mechanical \& Materials Engineering, University of Nebraska-Lincoln, Lincoln, Nebraska 68588, USA}

\affil[*]{\small amit.finkler@weizmann.ac.il}
\date{}

\begin{document}
\maketitle
\section*{{\large Abstract}}
\vspace{-0.25cm}
Characterizing nuclear spin environments in solid-state systems is challenging because of the random positions of isotopes and impurities, crystal disorder, and many-body interactions in the spin bath. Near the nitrogen-vacancy (NV) center in diamond, interacting spin baths give rise to complex dynamics that are difficult to capture analytically. Here, we develop a deep-learning approach to infer the \isotope[13]{C} concentration in diamond from single NV Hahn-echo signals, simulated with a disjoint-cluster approach including NV--\isotope[13]{C} hyperfine and \isotope[13]{C}--\isotope[13]{C} dipolar interactions. With added measurement noise, a neural network achieves 79.3\% accuracy for five concentrations between 1.1\% and 5.0\%, compared with 63.9\% for envelope fitting with a power-law calibration and 70.4\% for an optimal maximum-likelihood classifier based on the coherence time $T_2$. With a tighter concentration spacing, between 0.5\% and 5.0\%, the corresponding accuracies are 57.2\%, 41.9\%, and 46.9\%. Overall, the network outperforms these approaches by 15--22 and 9--17 percentage points, respectively, with and without this noise. These results demonstrate the potential of deep learning to extract information from complex spin bath dynamics beyond what $T_2$-based approaches can achieve.

\vspace{1cm}
\textbf{\\Keywords}: Nitrogen vacancy centers, deep learning, quantum sensing, spin coherence

\clearpage

\def\arraystretch{1}

\newpage

\onehalfspacing 

\newpage

\renewcommand\theequation{\arabic{equation}}
\vspace{-0.3cm}

\section*{Introduction}
Quantum sensing exploits the quantum-mechanical properties of qubits to probe physical quantities with high sensitivity and spatial resolution\,\cite{Degen2017}. In contrast to conventional sensors, quantum sensors can operate locally at the nanoscale, enabling the detection of individual nuclear and electronic spins\,\cite{Vasyukov2013, Esat2024, Zhao2012, Taminiau2012, Grinolds2014, Abobeih2019a}. These capabilities make quantum sensors particularly attractive for investigating complex materials in which microscopic interactions determine macroscopic behavior\,\cite{Rovny2024}.

A major platform for quantum sensing is provided by solid-state systems, including color centers in diamond\,\cite{Doherty2013, Rondin2014, Casola2018}, silicon carbide\,\cite{Koehl2011, Widmann2014a}, hexagonal boron nitride\,\cite{Gottscholl2020, Healey2022}, and molecular crystals\,\cite{Singh2025}. These systems combine optically addressable electron spins and long coherence times with the robustness and scalability of solid-state materials, providing a promising route toward practical quantum technologies\,\cite{Awschalom2018}. However, solid-state quantum systems are inherently embedded in complex and often disordered environments, where interactions with surrounding degrees of freedom lead to decoherence\,\cite{Wolfowicz2021}. Understanding the microscopic origins of decoherence is therefore essential for controlling and optimizing quantum systems. In quantum information processing, for example, decoherence directly limits fidelity by constraining the number of quantum operations (or gates) that can be performed within the coherence time\,\cite{Ladd2010, SarWangBlokEtAl2012}, while in quantum sensing, it can limit the achievable sensitivity and measurement time\,\cite{Degen2017}. Characterizing the environment responsible for decoherence is consequently an important step toward improving the performance of quantum devices.

Nitrogen-vacancy (NV) centers in diamond are prominent solid-state quantum sensors because their electronic spin can be initialized and read out optically, coherently manipulated with microwave fields, and operated under ambient conditions\,\cite{Acosta2013,Schirhagl2014}. These capabilities have enabled magnetic sensing and nanoscale nuclear magnetic resonance, including the detection and characterization of nearby individual nuclear spins\,\cite{Childress2006,Zhao2012}. In such measurements, the sensor response is often governed by a many-spin environment rather than a single, isolated coupling. Inferring the properties of this environment from an observed coherence trace is therefore an important inverse problem in quantum sensing\,\cite{Poteshman2025}.

For NV centers in diamond, the naturally occurring \isotope[13]{C} isotope is a dominant component of the nuclear spin bath. Hyperfine coupling between the NV electronic spin and nearby \isotope[13]{C} nuclei produces characteristic collapses and revivals in Hahn-echo coherence signals, while dipolar interactions within the nuclear bath produce the overall decay of the NV coherence\,\cite{Childress2006,Maze2008PRB}. Consequently, the Hahn-echo coherence time $T_2$ depends strongly on \isotope[13]{C} concentration. In isotopically purified diamond, markedly prolonged coherence times have been demonstrated\,\cite{Balasubramanian2009, Mizuochi2009}. Theoretical treatments further predict an approximately inverse dependence of $T_2$ on the \isotope[13]{C} concentration over the relevant range\,\cite{Maze2008PRB,Shi2014}.

Conventional analysis of a Hahn-echo trace typically compresses the time-domain signal into a small number of fitted parameters, most commonly a coherence time obtained from a stretched-exponential envelope \,\cite{Maze2008PRB, Mizuochi2009}. This approach provides a convenient and physically interpretable measure of decoherence, but it does not explicitly exploit the detailed collapse and revival structure of the signal. Those modulations depend on the particular spatial realization of the nuclear spin bath and therefore may contain information about bath properties that is not captured by an envelope fit alone.

Deep learning methods provide a complementary approach to this inference task. Rather than selecting signal features \emph{a priori}, a neural network model can learn correlations between the full measured time trace and the physical quantity of interest. The network can thus infer the physical quantity of interest directly from the time trace without fitting a potentially complex analytical model. Deep learning has already been applied to NV-based sensing, including nano-NMR\,\cite{Aharon2019}, individual nuclear-spin detection\,\cite{Jung2021}, noise spectroscopy\,\cite{Martina2023,Meneses2022}, and high-bandwidth magnetic sensing\,\cite{Haim2025}.

Here, we show that the full Hahn-echo coherence signal can be used to infer the \isotope[13]{C} concentration surrounding an NV center. We simulate NV--\isotope[13]{C} spin bath dynamics for concentrations between 0.5\% and 5.0\%, train a neural network to infer the concentration directly from the simulated signals, and compare its performance with approaches based on envelope fitting. The neural network outperforms these approaches both with and without measurement noise, including an optimal classifier based on the fitted coherence time $T_2$, indicating that the full signal carries information about the concentration beyond that captured by $T_2$ alone.

\clearpage
\section*{Results}\vspace{-0.2cm}

\subsection*{Theoretical framework}\vspace{-0.2cm}

\begin{figure}[ht!]
     \centering
\includegraphics[width=1.0\textwidth]{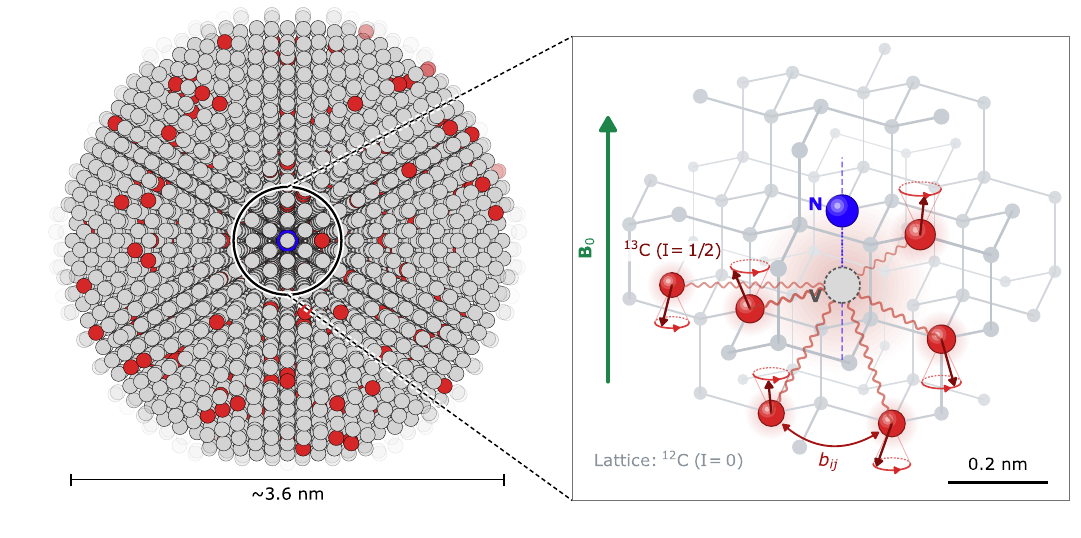}
     \hspace{0cm}
        \caption{\footnotesize{\textbf{An example of \isotope[13]{C} configuration around a single NV center in diamond}. Left: Surrounding \isotope[13]{C} nuclei in the diamond lattice obtained by truncating the diamond lattice to a spherical region of $\sim3.6$ nm diameter (shown for clarity, while the simulations use a sphere of radius 5 nm). The \isotope[12]{C} nuclei with $I=0$ are shown in gray, while the \isotope[13]{C} nuclei with $I=1/2$, which interact with the NV center, are shown in red. Right: magnification of a few-unit-cell region around the NV center, illustrating both the hyperfine interaction of the NV electron spin with surrounding \isotope[13]{C} nuclear spins under an applied magnetic 
        field $B_0$ aligned along the NV axis, as well as the inter-nuclear dipolar couplings $b_{ij}$ between \isotope[13]{C} spins.
        }}
        \label{lattice}
\end{figure}

In high-purity diamonds with low concentrations of paramagnetic impurities, the intrinsic coherence time $T_2$ of NV centers is limited by the surrounding bath of \isotope[13]{C} nuclear spins, through their hyperfine coupling to the NV and their mutual dipolar interactions (Fig.\,\ref{lattice})\,\cite{Balasubramanian2009, PhysRevB.85.115303, Shi2014}. For diamonds with a natural abundance of 1.1\,\%\,\isotope[13]{C}, the NV coherence time at room temperature can reach 650\,\textmu s, as demonstrated by Mizuochi et al.\,\cite{Mizuochi2009}. The NV coherence time scales approximately inversely with the \isotope[13]{C} concentration, $T_2\sim1/c$\,\cite{Maze2008PRB}, a dependence that can potentially be exploited to probe the \isotope[13]{C} nuclear spin environment. However, owing to the random positions of the \isotope[13]{C} nuclei, $T_2$ varies considerably between individual NV centers with the same concentration, and the Hahn-echo signals exhibit complex modulations that are not captured by a simple decay model.

\begin{figure}[ht!]
  \centering
    \includesvg[width=1.0\linewidth]{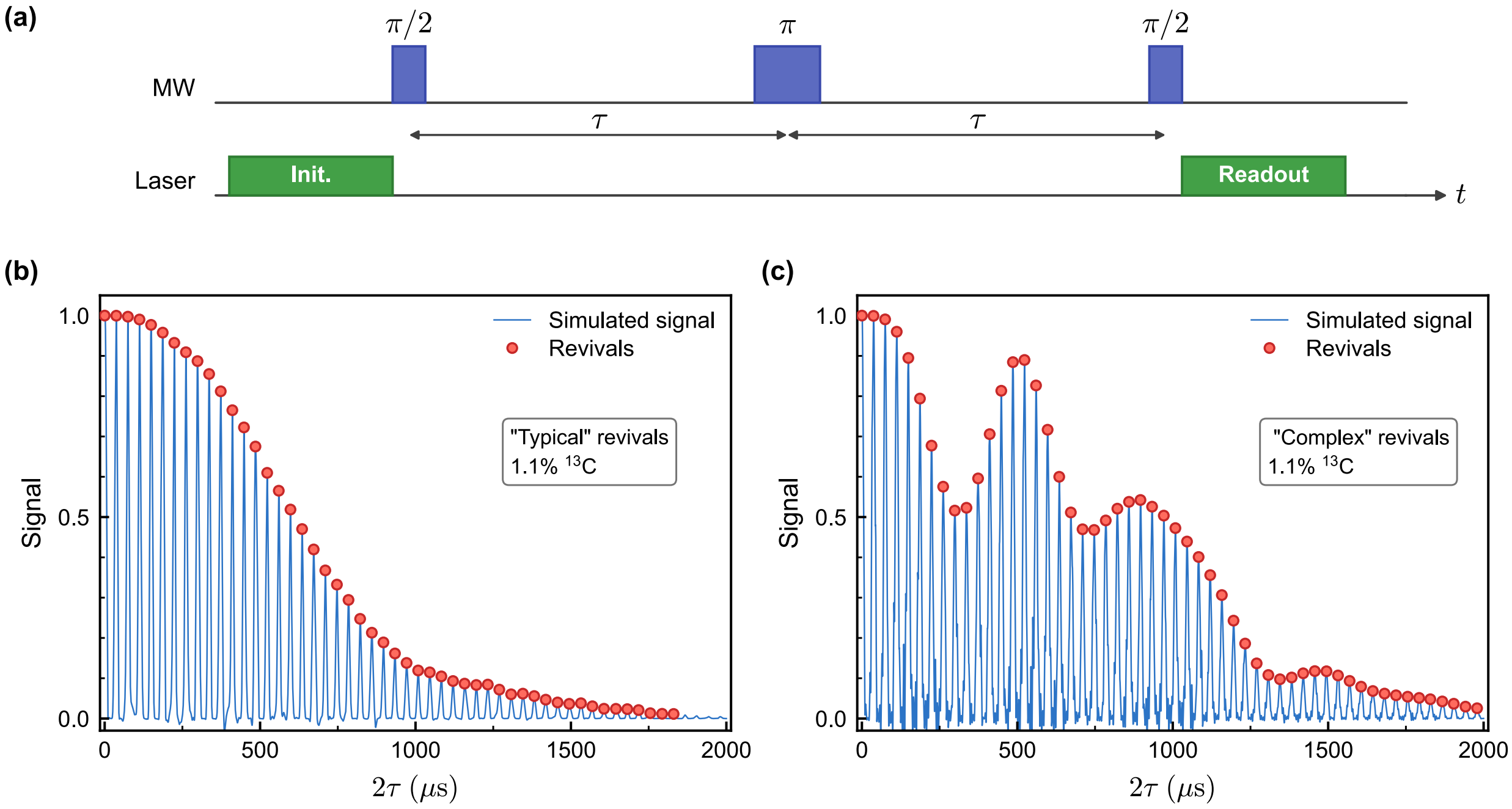}
{\phantomsubcaption\label{hahn_sequence}}
{\phantomsubcaption\label{typical_signal}}
{\phantomsubcaption\label{complex_signal}}
  \vspace{-0.3cm}
  \caption{\footnotesize{\textbf{Simulated Hahn-echo signals.} 
    (a) Hahn-echo pulse sequence: after optical initialization, a 
    $\pi/2$--$\pi$--$\pi/2$ microwave (MW) sequence with free-evolution 
    time $\tau$ is applied, followed by optical readout. 
    (b,c) Simulated signals (blue) for two different random 
    \isotope[13]{C} configurations at natural abundance (1.1\,\%, $\sim10^3$ spins in the bath). Echo revivals (red) occur at 
    multiples of the \isotope[13]{C} Larmor period at 50 G. 
    (b) A ``typical'' signal with a smooth revival envelope. 
    (c) A ``complex'' signal, in which a few \isotope[13]{C} 
    nuclei that are strongly coupled to the NV center and to each 
    other coherently modulate the revival envelope. 
    }}
  \label{t2_signals}
  \vspace{-0.4cm}
\end{figure}

Therefore, we aim to infer \isotope[13]{C} concentrations directly from NV quantum sensing signals, specifically using a Hahn-echo ($T_2$) pulse sequence (Fig.\,\ref{hahn_sequence}) that probes the system's coherence. To achieve this, we simulated Hahn-echo signals for a range of \isotope[13]{C} concentrations and trained a neural network on the full signals, comparing its performance with approaches based on the fitted $T_2$.

Because a sufficiently large, labeled experimental dataset spanning the range of \isotope[13]{C} concentrations considered here (0.5\% to 5.0\%) was unavailable, we utilized a spin Hamiltonian model to generate controlled realizations of the NV–\isotope[13]{C} spin system and to simulate the corresponding decoherence signals (\textcolor{black}{Sec.\,\ref{sec:signal_derivation} in the SI}). The model captures the primary interaction dynamics between the NV center and \isotope[13]{C} nuclear spins at different coordinates within a sphere of radius 5 nm (corresponding to an NV--\isotope[13]{C} coupling of $\sim 0.3$ kHz). To model the quantum system, we first generated the diamond lattice structure with the NV located at the center and its quantization axis along the z-axis. In each configuration, the coordinates of \isotope[13]{C} atoms are randomized based on their concentration. An example of such a realization is shown in Fig.\,\ref{lattice}, which shows a spherical cut of the diamond lattice with the NV center at the origin and the \isotope[12]{C} (in gray) and \isotope[13]{C} (in red) atoms surrounding it. The lattice is truncated spherically because of the radial dependence of the hyperfine and dipolar interactions as described by Eq.\,\ref{dipolar_tensor}. We restrict our analysis to NV centers with no \isotope[13]{C} nucleus on any of the three carbon sites adjacent to the vacancy (first shell), since NV centers with such a nucleus are easily distinguished by their large ($\approx 130$~MHz) hyperfine splitting in the ODMR spectrum\,\cite{Felton2009}. In the simulations, these sites are therefore always occupied by \isotope[12]{C}. Moreover, the intrinsic nitrogen nuclear spin (\isotope[14]{N} or \isotope[15]{N}) is omitted because for a magnetic field aligned with the NV axis, as used in this work, its axially symmetric hyperfine interaction reduces to a static shift that is refocused by the Hahn-echo sequence.


Using the spin coordinates, we constructed the full system Hamiltonian that governs its time evolution, utilizing the subspace of the spin-1 NV system spanned by the $m_s=0,-1$ manifold in the rotating frame to improve simulation efficiency. In this setting, the Hamiltonian of the system is 

\begin{equation}
\hat{\mathcal{H}}\approx\Delta S_{z}-\gamma_{\isotope[13]{C}}\sum_{n}\boldsymbol{B}\cdot\boldsymbol{g}_{n}^{\mathrm{eff}}(m_s)\cdot\boldsymbol{I}_{n}+\sum_{n,j}S_{z}A_{zj}^{n}I_{j}^{n}+\sum_{n>m}\boldsymbol{I}_{n}\cdot\boldsymbol{D}_{nm}^{\mathrm{eff}}(m_s)\cdot\boldsymbol{I}_{m}
\label{spin hamiltonian complex}
\end{equation}

where $\Delta$ is the detuning from the NV resonance frequency. The second term is the Zeeman interaction for \isotope[13]{C} spins, the third term is the hyperfine interaction between the electron and each \isotope[13]{C} nucleus, and the last term describes the dipolar interaction among the nuclei (overall $N_c(N_c-1)/2$ terms, where $N_c$ is the number of \isotope[13]{C} nuclei). Owing to the large zero-field splitting of the NV center, we apply the secular approximation with respect to the electron spin in the third term, neglecting the electron flip-flop terms $S_\pm I_\mp$ while keeping the pseudo-secular terms $S_zI_{x,y}$ (\textcolor{black}{Sec.\,\ref{sec:signal_derivation} in the SI}). The neglected flip-flop terms contribute at second order in perturbation theory, resulting in an $m_s$-dependent effective nuclear $g$ tensor, $\boldsymbol{g}_{n}^{\mathrm{eff}}=\mathbb{I}_3+\delta\boldsymbol{g}_{n}(m_s)$, and an electron-mediated correction to the nuclear--nuclear coupling, $\boldsymbol{D}_{nm}^{\mathrm{eff}}=\boldsymbol{D}_{nm}+\delta\boldsymbol{D}_{nm}(m_s)$\,\cite{Maze2008PRB} (\textcolor{black}{see Sec.\,\ref{sec:signal_derivation} in the SI}).
Following Maze et al.\,\cite{Maze2008PRB}, we model the hyperfine interaction between the NV electron spin and each \isotope[13]{C} nucleus as a point dipole--dipole coupling, with the electron spin located at the vacancy site, where most of the spin density resides\,\cite{Gali2008}. For nuclei beyond the first few shells, the contact term is small, and the dipolar form is a good approximation\,\cite{Gali2008, Smeltzer2011}. 
The dipolar tensor in Eq.\,\ref{spin hamiltonian complex} is given by
\begin{equation}
\boldsymbol{D}_{nm}=\frac{\mu_0 \gamma_n \gamma_m\hbar}{4\pi r_{nm}^3}(\mathbb{I}_3-3\hat{r}_{nm}\hat{r}_{nm}^T)
\label{dipolar_tensor}
\end{equation}
where $\mu_0$ is the vacuum magnetic permeability, $\gamma_n$ and $\gamma_m$ are the gyromagnetic ratios for the two spins, and $\vec{r}_{nm}$ is the vector connecting the coordinates of spins $n$ and $m$.

In units where $\hbar=1$, the system evolves as $\rho(t)=\exp{[-i\mathcal{\hat{H}}t]}\rho(0)\exp{[+i\mathcal{\hat{H}}t]}$ where $\rho(0)$ is the density matrix at $t=0$, given by $\rho(0)=\frac{1}{2^{N_c}}\ket{0}\bra{0}\otimes \mathbb{I}_{2^{N_c}}$, describing the initialized state of a polarized NV electron spin in $m_s=0$ and a bath of $N_c$ \isotope[13]{C} spins in the maximally mixed (infinite-temperature) state. The maximally mixed approximation is justified because the \isotope[13]{C} Zeeman splitting is at least six orders of magnitude smaller than $k_{\mathrm{B}}T$ under the conditions considered.
In the Hahn-echo sequence (Fig.\,\ref{hahn_sequence}), after the first $\pi/2$, the NV center is prepared in the superposition state $\left|+\right\rangle =\frac{1}{\sqrt{2}}\left(\left|0\right\rangle +\left|-1\right\rangle \right)$  and the signal is essentially the probability of measuring this same state at the end of the pulse sequence (just before the last $\pi/2$ pulse that converts coherences into populations). Namely, the measured signal is the probability $p_{\left|+\right\rangle }(t) = \mathrm{Tr}\left[\left(\left|+\right\rangle \left\langle +\right|\otimes \mathbb{I}_{2^{N_c}}\right)\rho(t)\right]$. 

As the evolution of the \isotope[13]{C} spins is conditional on the spin quantum number $m_s$ of the NV center, we obtain the following equation (\textcolor{black}{Sec.\,\ref{sec:signal_derivation} in the SI})

\begin{equation}
p_{\left|+\right\rangle }=\frac{1}{2}+\frac{1}{2^{N_c+1}}\mathrm{Re}\left(\mathrm{Tr}\left[U_{0}^{\dagger}U_{-1}^{\dagger}U_{0}U_{-1}\right]\right)  \label{derived_signal}    
\end{equation}
where $U_{0}$ and $U_{-1}$ are the propagators for when the NV is at $m_s=0$ and $m_s=-1$ respectively.

However, simulating a system with many spins in the bath is a challenging task due to exponential scaling with $2^N$ (with $2^N \times 2^N$ Hamiltonian and density matrices), where $N$ is the number of spins in the system.
To address this, we employed a sorting-and-clustering algorithm that significantly reduces simulation complexity\,\cite{Maze2008PRB}. With this algorithm, we obtain non-overlapping (disjoint) clusters in which intragroup interactions are stronger than intergroup ones, and the intergroup interactions are neglected. 
Within this approximation, our signal (Eq.\,\ref{derived_signal}) is now given by
\begin{equation}
p_{\left|+\right\rangle }=\frac{1}{2}+\frac{1}{2}\mathrm{Re}\prod_{i=1}^{N_{\mathrm{clus}}}S_{i}  \label{derived_signal_overall}    
\end{equation}
where $S_{i}=2^{-n_i}\,\mathrm{Tr}_i\!\left[U_{0}^{\dagger}U_{-1}^{\dagger}U_{0}U_{-1}\right]$ is the normalized trace over the $n_i$ spins of cluster $i$ (with $\sum_i n_i=N_c$), known as the pseudospin\,\cite{Maze2008PRB}. For convenience, throughout this work, we refer to the real part of the total pseudospin, $S=\mathrm{Re}\prod_{i}S_{i}$, as the signal, such that $p_{\left|+\right\rangle }=(1+S)/2$. $S=1$ corresponds to full coherence, while the decay $S\to0$ at long times corresponds to complete decoherence.

Using this algorithm with a maximum cluster size of $g=6$ spins, following Maze et al.\,\cite{Maze2008PRB}, we generated Hahn-echo decoherence datasets across varying \isotope[13]{C} concentrations (\textcolor{black}{Sec.\,\ref{sec:simulated_signals} in the SI}). This cluster size provides a good balance between computational efficiency and convergence of the disjoint-cluster approximation (\textcolor{black}{Sec.\,\ref{sec:disjoint_convergence} in the SI}).


An example of the simulated signals with 1.1\% \isotope[13]{C} nuclear spins is shown in Fig.\,\ref{typical_signal} where one can observe the modulations (collapses and revivals) of the NV coherence at the Larmor precession frequency of the \isotope[13]{C} nuclear spins, due to entanglement with the \isotope[13]{C} bath\,\cite{Childress2006}. The decoherence is essentially the result of multiple dipolar interactions among the nuclear spins in the bath. Without these interactions, the NV coherence would not decay for a magnetic field aligned with the NV axis (it would only be modulated by hyperfine interactions as discussed in \textcolor{black}{Sec.\,\ref{sec:signal_derivation} in the SI}). Fig.\,\ref{complex_signal} shows additional complex and coherent modulations that can arise from strongly coupled \isotope[13]{C} nuclear spins in the bath\,\cite{Childress2006, Maze2008}. Thus, the overall environment can be viewed as composed of strongly and weakly interacting nuclei, with the latter constituting the rest of the bath, allowing us to observe both effects simultaneously.

\subsection*{Data generation}\vspace{-0.2cm}
Using Python and the QuTiP library\,\cite{johansson2013qutip}, we simulated the NV--\isotope[13]{C} system to obtain a single NV decoherence signal dictated by the hyperfine interaction with the \isotope[13]{C} bath and the \isotope[13]{C}--\isotope[13]{C} dipolar intrabath interactions.
To sample the distribution of nuclear spin configurations across the investigated concentration range, we generated 1,000 independent realizations for each of ten \isotope[13]{C} concentrations (from 0.5\,\% to 5.0\,\%), with magnetic fields between 40\,G and 60\,G aligned with the NV axis, resulting in 10,000 simulated decoherence signals.

To mimic measurement noise, Gaussian noise with zero mean and standard deviation $\sigma$, relative to the normalized signal, was added independently at each time point. Unless stated otherwise, we use $\sigma=0.04$, comparable to the photon shot noise of typical averaged Hahn-echo measurements (\textcolor{black}{Sec.\,\ref{sec:noisy_signals} in the SI}). To assess the robustness to noise, we also generated datasets with $\sigma$ between 0 and 0.10 and trained a separate NN for each.

The convergence of the disjoint-cluster approximation with $g=6$ was verified up to the highest concentration, and our implementation showed good agreement with the conventional cluster-correlation expansion (CCE) method\,\cite{Onizhuk2021} (\textcolor{black}{Sec.\,\ref{sec:cce_vs_disjoint} in the SI}).
Using the generated dataset, we trained and evaluated several neural-network (NN) architectures to infer the \isotope[13]{C} concentration from Hahn-echo decoherence signals, an inference that is nontrivial owing to the complex modulations induced by the nuclear spin bath (as shown in Fig.\,\ref{t2_signals}).

\subsection*{Neural network training and performance}
\begin{figure}[h!]
  \centering
\includegraphics[width=1.0\linewidth]{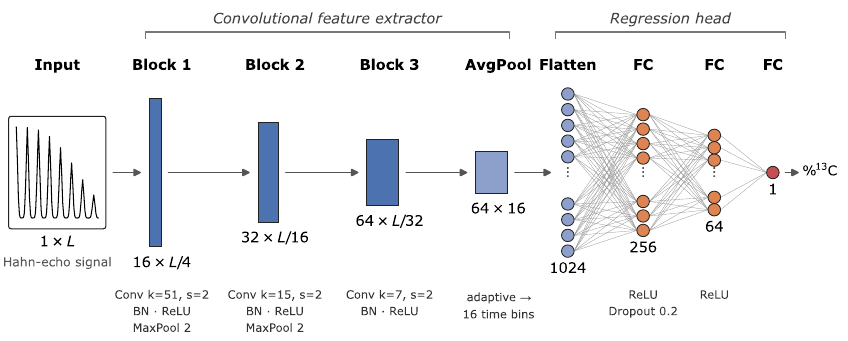}

  \vspace{-0.3cm}
  \caption{\footnotesize{\textbf{Neural-network architecture.} 
    A 1D convolutional network maps a Hahn-echo signal of length $L$ 
    to the \isotope[13]{C} concentration. Three convolutional blocks 
    extract features, each consisting of a convolution (kernel size 
    $k$, stride $s$), batch normalization (BN), a rectified linear 
    unit (ReLU) activation and, in the first two blocks, max pooling. 
    The features are average-pooled to $64 \times 16$, flattened, and 
    passed through fully connected (FC) layers of 256 (with dropout probability $0.2$) 
    and 64 units to a single output. The network is trained with a 
    mean squared error (MSE) loss.}}
  \label{NN_schemes}
  \vspace{-0.4cm}
\end{figure}

\vspace{-0.2cm}
For training the NN, we used a dedicated workstation equipped with an NVIDIA GeForce RTX 4090 graphics processing unit (GPU). We explored various neural network architectures, including fully connected neural networks (FCNN) and one-dimensional convolutional neural networks (1D CNN), and found the latter to perform best. The chosen architecture is shown in Fig.\,\ref{NN_schemes}.

A 1D convolutional layer applies a set of learnable kernels along the time axis of the input signal (\textcolor{black}{see Sec.\,\ref{sec:NN}} in the SI for more details). For a single input and output channel, the $j$-th output element is $y_j=g\left(b+\sum_{l=0}^{k-1} w_l\, x_{sj+l}\right)$, where $\mathbf{x}$ is the input, $w_l$ are the kernel weights, $b$ is the bias, $k$ and $s$ are the kernel size and stride, and $g$ is a non-linear activation function, the rectified linear unit $\text{ReLU}(x)=\text{max}(0,x)$ in our case.
Because the same kernel is applied across the entire signal, convolutional layers are well suited to capture local features, such as the modulations of the Hahn-echo signal, independent of their position in time. The extracted features are then passed to fully connected layers, $\hat{y}=g\left(w_0+\mathbf{x^TW}\right)$, where $\mathbf{W}$ is the matrix of weights and $w_0$ is the vector of biases, with a linear final layer that outputs the concentration. During training, the algorithm updates weights and biases using gradient descent and backpropagation to minimize a loss function that measures the difference between the predicted and true values.

The NN is trained as a regressor to output the \isotope[13]{C} concentration as a continuous value, using the mean squared error (MSE) loss function, which measures the error between each predicted value $\hat{y}$ and its target $y$. A classifier with a cross-entropy loss gave comparable accuracies but is restricted to the discrete training concentrations, whereas a continuous output is more general and also allows interpolation between them (\textcolor{black}{see Sec.\,\ref{sec:interpolation} in the SI}). The optimizer used is Adam, which adjusts a neural network's weights to minimize the loss function and improve the model's performance during training\,\cite{Kingma2014}. The training process was carried out using the PyTorch framework\,\cite{Paszke2019}. For each concentration, 700 signals were used for training and 300 for validation. All accuracies reported in this work are evaluated on the validation set, and no separate test set was used (\textcolor{black}{see Sec.\,\ref{sec:NN} in the SI}).

\begin{figure}[h!]
  \centering

  \begin{subfigure}[t]{1.0\textwidth}  
    \phantomsubcaption\label{MSE_5}
    \stackinset{l}{0pt}{t}{0pt}{\footnotesize\textbf{(a)}}%
      {\includegraphics[width=\linewidth]{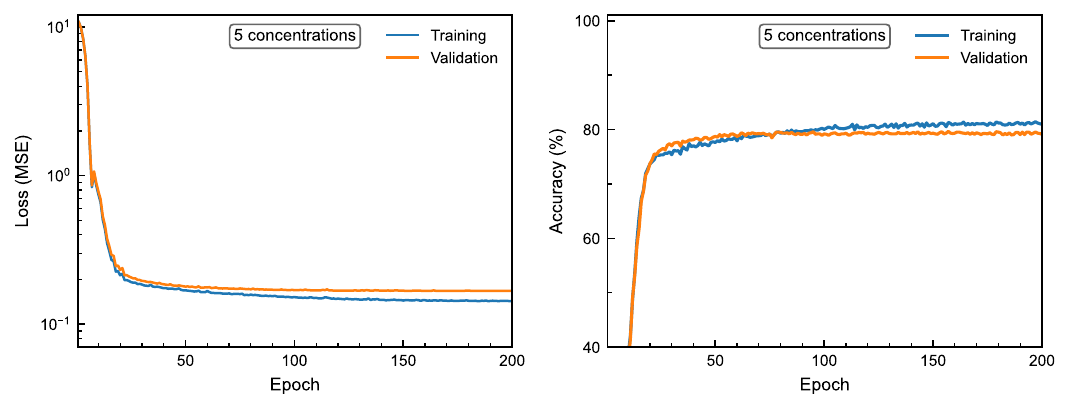}}
  \end{subfigure}
  
  \vspace{-0.1cm}
  
  \begin{subfigure}[t]{1.0\textwidth}  
    \phantomsubcaption\label{MSE_10}
    \stackinset{l}{0pt}{t}{0pt}{\footnotesize\textbf{(b)}}%
      {\includegraphics[width=\linewidth]{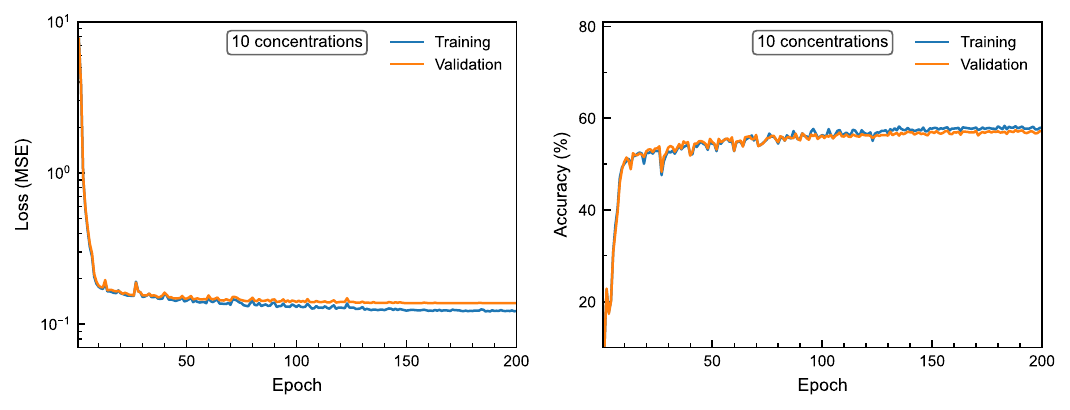}}
  \end{subfigure}

  \vspace{-0.3cm}
      \caption{\footnotesize{\textbf{NN training.} MSE loss (left) and prediction accuracy (right) vs. epoch for the training (blue) and validation (orange) sets, using noisy data ($\sigma=0.04$). (a) NN trained on five discrete \isotope[13]{C} concentrations (1.1, 2.0, 3.0, 4.0, and 5.0\,\%). (b) NN trained on ten discrete concentrations (0.5, 1.1, 1.5, 2.0, 2.5, 3.0, 3.5, 4.0, 4.5, and 5.0\,\%). A prediction is counted as accurate when it lies within $\pm0.5$\,\% (a) or $\pm0.25$\,\% (b) of the true concentration, except for 1.1\,\%, for which slightly narrower, and therefore more conservative, ranges of 0.60--1.55\,\% (a) and 0.85--1.30\,\% (b) are used (\textcolor{black}{Table\,\ref{tab:class_bounds} in the SI}).}}
  \label{MSE_training}
  \vspace{-0.4cm}
\end{figure}

To optimize the network, we employed a cosine annealing learning rate scheduler\,\cite{Loshchilov2016}. This scheduler maintains a higher learning rate in earlier epochs to encourage exploration of the loss landscape, then smoothly decays it to fine-tune the weights and stabilize convergence. Overfitting was mitigated by dropout, added noise, and retaining a model from a late stage of training with near-minimal validation loss (\textcolor{black}{see Sec.\,\ref{sec:NN} in the SI}). 
As shown in Fig.\,\ref{MSE_training}, the loss decreases by about two orders of magnitude within the first $\sim$25 epochs and then converges slowly, while the validation accuracy plateaus after $\sim$60 epochs. For both concentration sets, the gap between the training and validation curves remains small and does not widen much with further training, indicating limited overfitting.

To quantify performance, a prediction was counted as accurate when it fell within a fixed range around the true concentration (\textcolor{black}{Sec.\,\ref{sec:NN} in the SI}). For five widely separated \isotope[13]{C} concentrations (1.1, 2.0, 3.0, 4.0, and 5.0\,\%), the NN achieved an accuracy of 79.3\,\% on noisy data ($\sigma=0.04$, Fig.\,\ref{MSE_5}) and 84.1\,\% on noise-free data (\textcolor{black}{Sec.\,\ref{sec:simulated_signals} in the SI}). When further challenging the NN with ten concentrations from 0.5\,\% to 5.0\,\%, the accuracy decreased to 57.2\,\% on noisy data (Fig.\,\ref{MSE_10}) and 62.1\,\% on noise-free data (\textcolor{black}{Sec.\,\ref{sec:simulated_signals} in the SI}). This reduction is most probably related to the high similarity between signals at higher \isotope[13]{C} concentrations, where their distributions overlap, as discussed in the following subsection.

We also explored incorporating an additional dataset for each \isotope[13]{C} configuration, consisting of Ramsey signals that probe the dephasing time of the system ($T_2^*$) due to quasi-static noise. These signals decay much faster, with characteristic timescales of $\sim3\,\text{\textmu s}$ at natural abundance (\textcolor{black}{see Sec.\,\ref{sec:ramsey_signals} in the SI}). However, at higher \isotope[13]{C} concentrations, the Ramsey signals exhibit more complex behavior, making it difficult for the NN to extract information about the system. When using the noise-free Ramsey signals alone, we obtained a very low accuracy of $\sim30\,\%$ across ten concentrations, whereas combining the Ramsey and Hahn-echo signals as inputs to the NN yielded no improvement over using the Hahn-echo data alone.

\subsection*{Comparison with envelope fitting approaches}\vspace{-0.2cm}
A natural question is whether neural networks provide an advantage over envelope fitting of the decoherence signal. While envelope fitting can capture the overall decay and extract the coherence time $T_2$, it does not necessarily capture the additional information encoded in the signal's complex modulation features. As demonstrated below, for \isotope[13]{C} concentrations between 0.5\,\% and 5.0\,\%, the NN substantially outperforms two approaches that infer the concentration from the extracted $T_2$. It improves the accuracy by 15--22 percentage points compared with power-law fitting, in which $T_2$ is converted into a concentration by a power-law calibration, and by 9--17 percentage points compared with maximum-likelihood classification from $T_2$.

Since each signal contains collapses and revivals due to the \isotope[13]{C} Larmor precession, we first post-processed the data to extract the envelope of the revivals in order to fit it (\textcolor{black}{see Sec.\,\ref{sec:envelope_fitting} in the SI}). The envelope is usually fitted to $\exp[-(2\tau/T_2)^3]$\,\cite{Mizuochi2009}. However, we observed that a fixed exponent does not describe the signals well, so we set the exponent as a free parameter, $\exp[-(2\tau/T_2)^n]$, to achieve a better fitting accuracy.

\begin{figure}[ht!]
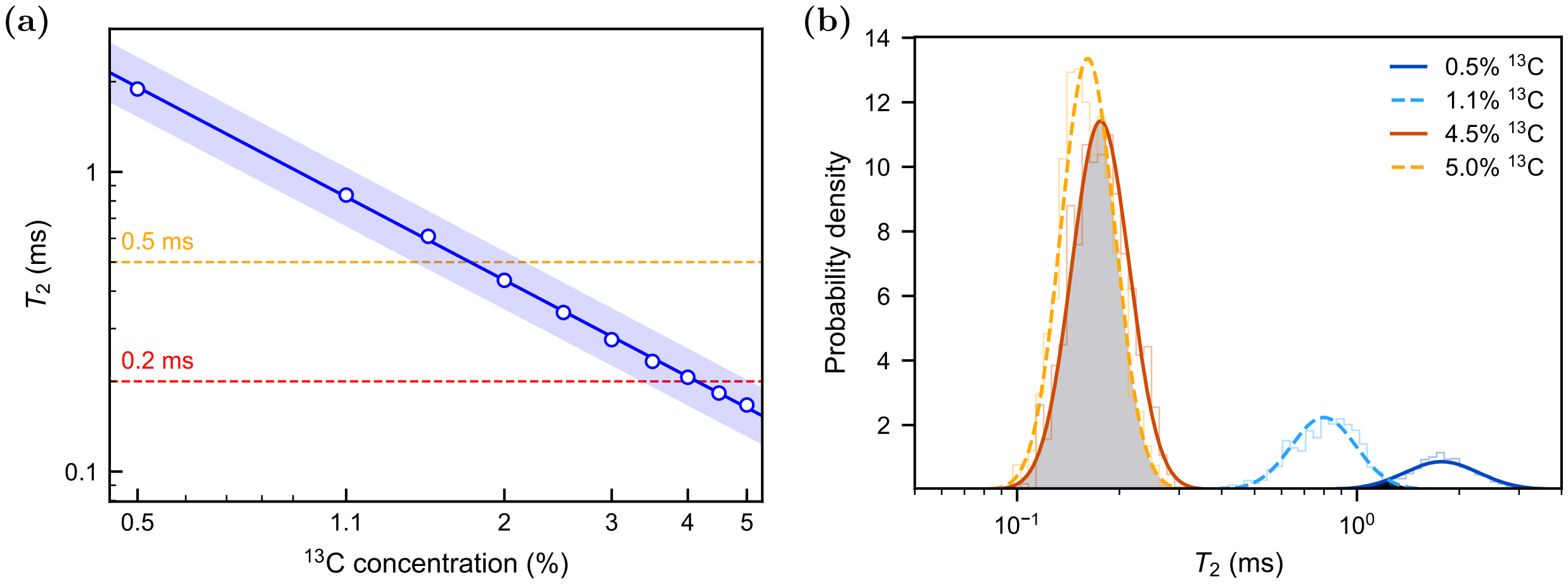

     \centering
    \begin{subfigure}[t]{0.495\textwidth}  
    \phantomsubcaption{}\label{t2_vs_c}
    \stackinset{l}{0pt}{t}{0pt}{\footnotesize\textbf{(a)}}%
    {\includesvg[width=1.0\linewidth]{Figures/t2_vs_c_sem.svg}}
  \end{subfigure}\hfill
\hspace{-1 mm}
    \begin{subfigure}[t]{0.495\textwidth}  
\phantomsubcaption{}\label{t2_histogram_overlap}
    \stackinset{l}{0pt}{t}{0pt}{\footnotesize\textbf{(b)}}%
    {\includesvg[width=1.0\linewidth]{Figures/t2_histogram_overlap_hist_colors.svg}}
  \end{subfigure}

     \caption{\footnotesize \textbf{Coherence time $T_2$ versus 
    \isotope[13]{C} concentration.} 
    (a) Mean $T_2$ (circles are the mean over 1000 bath realizations) as a function of \isotope[13]{C} concentration on a log--log scale (using noise-free signals). The shaded band indicates the 16th--84th percentile range across realizations, with power-law fits to its boundaries. Standard errors are smaller than the markers. The solid line shows a weighted power-law fit, $T_2 = A\,c^{-\alpha}$, yielding $A = 0.91 \pm 0.04$~ms and $\alpha = 1.07 \pm 0.03$. Dashed lines indicate $T_2 = 0.5$ and $0.2$~ms. At higher concentrations, the decreasing relative separation between neighboring concentrations, combined with an approximately constant relative spread, makes them increasingly difficult to distinguish. The data include both training and validation signals.
    (b) Distributions of $T_2$ for 0.5\%, 1.1\%, 4.5\% and 5.0\% \isotope[13]{C} (histograms over 1000 bath realizations each), with Gaussian fits in $\log T_2$ (dashed and solid lines). Densities are normalized to unit area in $T_2$. The overlap (shared area of the histograms, 0 for fully separated and 1 for identical distributions) is 0.05 between 0.5\% and 1.1\% (black) and 0.81 between 4.5\% and 5.0\% (shaded gray).}

     \label{t2_vs_c_fig}
\end{figure}

Fig.\,\ref{t2_vs_c} shows the resulting $T_2$ as a function of the \isotope[13]{C} concentration $c$ on a logarithmic scale, where one can observe the $\sim1/c$ dependence described by Maze et al.\,\cite{Maze2008PRB}, who proposed the relationship $T_2\sim(\bar{C}A_c)^{-1/2}$. Here, $\bar{C}$ is the averaged nuclear--nuclear dipolar interaction in the bath and $A_c$ is a characteristic electron--nuclear interaction. Since both interactions decay as $r^{-3}$ and the average distance between spins scales with the concentration as $c^{-1/3}$, both interactions scale linearly with $c$, and thus $T_2\propto1/c$. A power-law fit to our data yields $T_2\propto c^{-\alpha}$ with $\alpha=1.07\pm0.03$, in good agreement with this prediction. However, $T_2$ varies considerably between bath realizations, with a relative spread that is approximately the same for all concentrations. Since $T_2\propto1/c$, the relative difference in $T_2$ between neighboring concentrations decreases at higher concentrations. The $T_2$ changes by a factor of $\sim$2 between 0.5\,\% and 1.1\,\%, but only by a factor of $\sim$1.1 between 4.5\,\% and 5.0\,\%. As a result, the $T_2$ distributions of neighboring concentrations overlap increasingly at higher concentrations. Quantitatively, the overlap between the $T_2$ distributions is only 0.05 between 0.5\,\% and 1.1\,\%, but 0.81 between 4.5\,\% and 5.0\,\% (Fig.\,\ref{t2_histogram_overlap}). This overlap fundamentally limits how well a method relying on $T_2$ alone can distinguish neighboring concentrations.

Based on this dependence, we predicted the \isotope[13]{C} concentration from the fitted $T_2$ and compared the performance with that of the NN. As for the NN, we used the training data (700 signals per concentration, 7,000 signals in total) to determine the $T_2$ versus concentration dependence, and then predicted the concentration of the 3,000 validation signals. We refer to this approach as power-law fitting. Predictions were evaluated with the same accepted ranges as for the NN (\textcolor{black}{see Table\,\ref{tab:class_bounds} in the SI}). To ensure that the comparison is not limited by the power-law calibration, we also assigned each validation signal directly to the concentration whose $T_2$ distribution in the training set, described by a Gaussian in $\log T_2$, is most likely (maximum-likelihood classification as described in \textcolor{black}{Sec.\,\ref{sec:ml_t2} in the SI}). This is the optimal decision rule based solely on $T_2$. However, unlike power-law fitting, it assigns every signal to one of the investigated concentrations, so that no predictions fall outside the accepted ranges.

\begin{figure}[ht!]
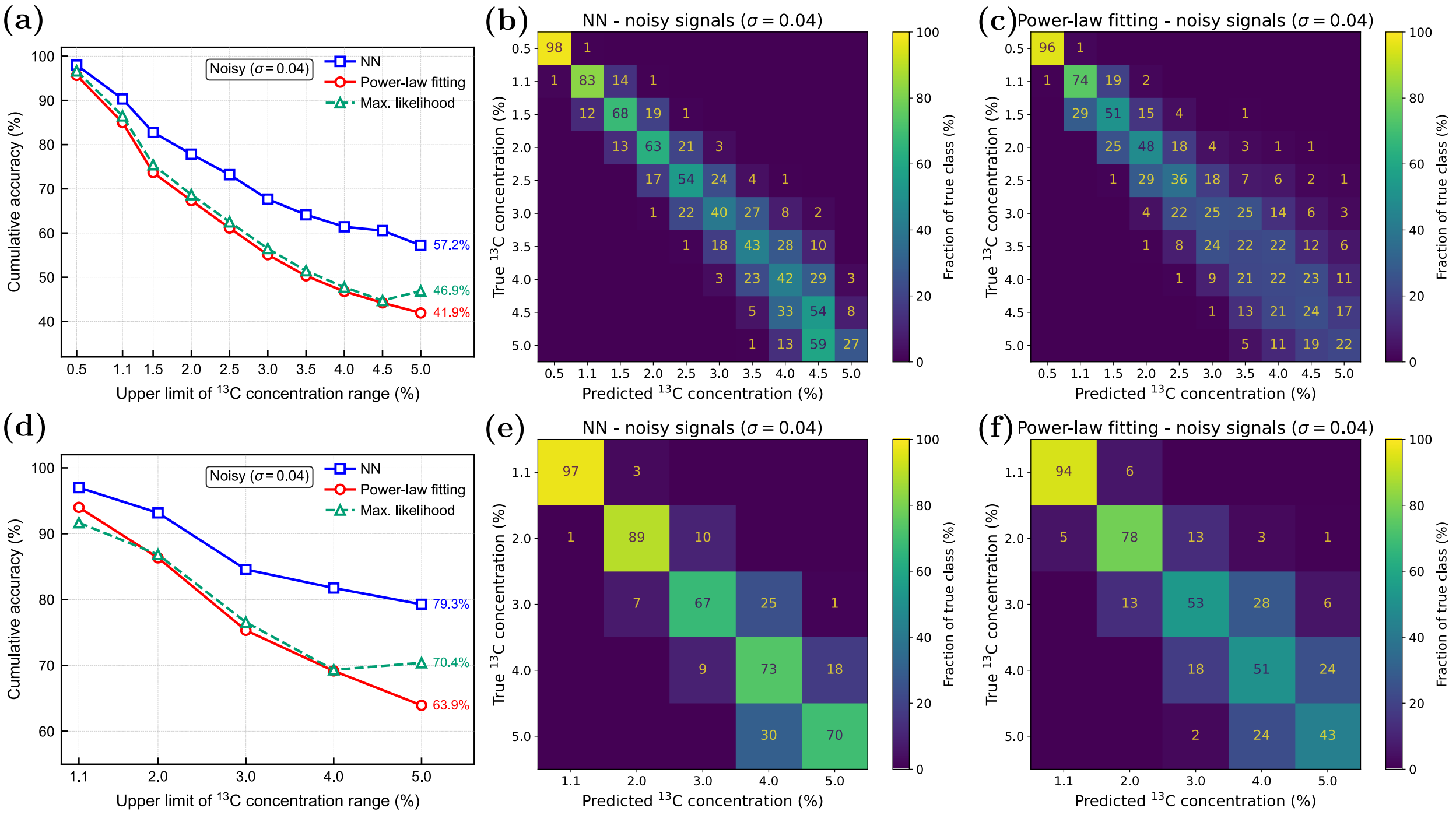

     \centering
    \begin{subfigure}[b]{0.33\textwidth}  
\phantomsubcaption{}\label{cumulative_accuracy_10c}
    \stackinset{l}{0pt}{t}{-0.4cm} {\footnotesize\textbf{(a)}}
    {\includesvg[width=1.0\linewidth]{Figures/accumulated_accuracy_10c_sig04_new.svg}}
  \end{subfigure}\hfill
\hspace{-1 mm}
    \begin{subfigure}[b]{0.33\textwidth}  
\phantomsubcaption{}\label{NN_confusion_10c_sig04}
    \stackinset{l}{0pt}{t}{0pt}{\footnotesize\textbf{(b)}}%
    {\includesvg[width=1.0\linewidth]{Figures/NN_confusion_10c_sig04.svg}}
  \end{subfigure}
\hspace{-1 mm}
    \begin{subfigure}[b]{0.33\textwidth}  
\phantomsubcaption{}\label{fitting_confusion_10c_sig04}
    \stackinset{l}{0pt}{t}{0pt}{\footnotesize\textbf{(c)}}%
    {\includesvg[width=1.0\linewidth]{Figures/fitting_confusion_10c_sig04.svg}}
  \end{subfigure}

    
    \begin{subfigure}[b]{0.33\textwidth}  
\phantomsubcaption{}\label{cumulative_accuracy_5c}
    \stackinset{l}{0pt}{t}{-0.4cm} {\footnotesize\textbf{(d)}}
    {\includesvg[width=1.0\linewidth]{Figures/accumulated_accuracy_5c_sig04_new.svg}}
  \end{subfigure}\hfill
\hspace{-1 mm}
    \begin{subfigure}[b]{0.33\textwidth}  
\phantomsubcaption{}\label{NN_confusion_5c_sig04}
    \stackinset{l}{0pt}{t}{0pt}{\footnotesize\textbf{(e)}}%
    {\includesvg[width=1.0\linewidth]{Figures/NN_confusion_5c_sig04.svg}}
  \end{subfigure}
\hspace{-1 mm}
    \begin{subfigure}[b]{0.33\textwidth}  
\phantomsubcaption{}\label{fitting_confusion_5c_sig04}
    \stackinset{l}{0pt}{t}{0pt}{\footnotesize\textbf{(f)}}%
    {\includesvg[width=1.0\linewidth]{Figures/fitting_confusion_5c_sig04.svg}}
  \end{subfigure}

  \vspace{-0.3cm}
  \caption{\footnotesize{\textbf{Concentration estimation: NN vs. envelope fitting}. All signals include Gaussian noise with $\sigma = 0.04$.
(a) Cumulative accuracy of the NN (blue), power-law fitting (red), and maximum-likelihood classification from $T_2$ (dashed green, \textcolor{black}{see Sec.\,\ref{sec:ml_t2} in the SI}) for ten concentrations (0.5--5.0\,\%). At each point, the accuracy is evaluated over all concentrations from the lowest value up to the concentration indicated on the horizontal axis. Lines serve as guides to the eye. The maximum-likelihood curve follows power-law fitting except at 5.0\,\%, where it assigns signals that power-law fitting places outside the investigated range to the highest concentration.
(b) Confusion matrix for the NN across the ten concentrations. Each row corresponds to a true concentration and shows the percentage of its 300 validation signals assigned to each predicted concentration, according to the accepted ranges in \textcolor{black}{Table\,\ref{tab:class_bounds}}. Empty cells correspond to values that round to zero.
(c) Same as (b), for power-law fitting. Predictions falling outside all accepted ranges are not shown, so some rows sum to less than 100\,\%. These are mainly overestimated concentrations at the high end (e.g., 43\,\% of the 5.0\,\% signals).
(d) Same as (a), but for five concentrations (1.1--5.0\,\%), using a separate NN trained on this concentration set.
(e) Confusion matrix for the NN across the five concentrations.
(f) Confusion matrix for power-law fitting across the five concentrations, with predictions outside the accepted ranges omitted as in (c) (e.g., 31\,\% of the 5.0\,\% signals).
}}
  \label{accumulated_accuracy_with_noise}
  \vspace{-0.4cm}
\end{figure}

As shown in Fig.\,\ref{accumulated_accuracy_with_noise}, the NN performs better than both $T_2$-based approaches. Figs.\,\ref{cumulative_accuracy_10c} and \ref{cumulative_accuracy_5c} show the cumulative accuracy as the number of concentrations is increased, for 10 and 5 concentrations, respectively. For the estimation of 10 different concentrations with noisy signals ($\sigma=0.04$), we obtain an overall accuracy of 57.2\,\% for the NN, compared with 41.9\,\% for power-law fitting and 46.9\,\% for maximum-likelihood classification. For noise-free signals, the corresponding accuracies are 62.1\,\%, 40.8\,\%, and 45.1\,\% (\textcolor{black}{see Sec.\,\ref{sec:simulated_signals} in the SI}).


This results in a considerable improvement in performance, with the NN achieving an overall accuracy 15.3 percentage points higher than that of power-law fitting. Moreover, the NN exceeds maximum-likelihood classification by 10.3 percentage points. We attribute part of this difference to the complex modulation features present in the signals, which are difficult to describe analytically. An envelope model such as a stretched exponential reduces each signal to only $T_2$ and a stretching exponent. This is where the advantage of using an NN becomes apparent. Rather than relying on an explicit analytical model of the signal, the NN can learn the relevant features directly from the full signal. It is important to note, however, that if the signals exhibited a simple exponential decay without complex modulation features, envelope fitting would likely be sufficient for inferring the \isotope[13]{C} concentration, and the use of an NN would provide little or no advantage.

The confusion matrices for the NN (Fig.\,\ref{NN_confusion_10c_sig04}) and power-law fitting (Fig.\,\ref{fitting_confusion_10c_sig04}) show how the accuracy depends on concentration. Overall, the NN confusion matrices are concentrated in a narrow band around the diagonal, whereas those of power-law fitting show considerably more off-diagonal elements, reflecting a broader distribution of prediction errors.
For both methods, the accuracy is highest at low concentrations and decreases at higher concentrations, where the $T_2$ distributions of neighboring concentrations increasingly overlap (Fig.\,\ref{t2_histogram_overlap}). For the NN, the accuracy decreases from 98\,\% at 0.5\,\%\,\isotope[13]{C} to 40--54\,\% between 3.0\,\% and 4.5\,\%\,\isotope[13]{C}, with nearly all errors assigned to neighboring concentrations. At 5.0\,\%\,\isotope[13]{C}, the edge of the training range, most predictions are pulled toward 4.5\,\%\,\isotope[13]{C}, as is typical for regression at the boundary of the training data. For power-law fitting, the diagonal drops to 22--25\,\% above 3.0\,\%\,\isotope[13]{C}, the errors spread over several concentrations, and at the highest concentrations a substantial fraction of predictions overestimates the concentration and falls outside the investigated range (e.g., 43\,\% of the 5.0\,\%\,\isotope[13]{C} signals). 

Maximum-likelihood classification (\textcolor{black}{see Sec.\,\ref{sec:ml_t2} in the SI}) behaves differently at this edge. Because no predictions fall outside the investigated range, its highest class has no upper bound, and all signals with $T_2$ shorter than the threshold between 4.5\,\%\,\isotope[13]{C} and 5.0\,\%\,\isotope[13]{C} are assigned to 5.0\,\%\,\isotope[13]{C}. This includes the signals that power-law fitting overestimates beyond the investigated range, which raises the accuracy at 5.0\,\%\,\isotope[13]{C} to 66\,\%. An NN trained as a classifier, whose highest class is likewise unbounded, shows the same behavior at the edge (\textcolor{black}{see Sec.\,\ref{sec:classification} in the SI}). At all other concentrations, the accuracies of maximum-likelihood classification remain within a few percentage points of those of power-law fitting, indicating that the accuracy of any $T_2$-based estimation is limited by the overlap of the $T_2$ distributions rather than by the conversion from $T_2$ to concentration. The NN thus partially compensates for, but does not overcome, the intrinsic realization-to-realization variability of the \isotope[13]{C} bath, which fundamentally limits the concentration resolution at higher concentrations. Accordingly, the cumulative accuracy of the NN drops below 80\,\% once concentrations of 2.0\,\%\,\isotope[13]{C} and above are included, compared with 1.5\,\%\,\isotope[13]{C} for both $T_2$-based approaches (Fig.\,\ref{cumulative_accuracy_10c}). The cumulative accuracies of maximum-likelihood classification and power-law fitting follow each other closely up to 4.5\,\%\,\isotope[13]{C} and separate only when 5.0\,\%\,\isotope[13]{C} is included, where the open-ended highest class of maximum-likelihood classification raises its overall accuracy to 46.9\,\%, compared with 41.9\,\% for power-law fitting. The NN remains well above both over the entire concentration range.

When we reduced the resolution to five concentrations (1.1, 2.0, 3.0, 4.0, and 5.0\,\%\,\isotope[13]{C}), with correspondingly wider accepted ranges (\textcolor{black}{Table\,\ref{tab:class_bounds} in the SI}), the overall accuracy improved to 79.3\,\% for the NN, compared with 63.9\,\% for power-law fitting and 70.4\,\% for maximum-likelihood classification (Fig.\,\ref{cumulative_accuracy_5c}). Even at this reduced resolution, the NN outperformed power-law fitting by 15.4 percentage points and maximum-likelihood classification by 8.9 percentage points. For noise-free signals, the corresponding accuracies are 84.1\,\%, 62.1\,\%, and 68.1\,\%, which gives a gap of 22.0 and 16.0 percentage points (\textcolor{black}{Sec.\,\ref{sec:simulated_signals} in the SI}). The confusion matrices for five concentrations for the NN (Fig.\,\ref{NN_confusion_5c_sig04}) and power-law fitting (Fig.\,\ref{fitting_confusion_5c_sig04}) show the same qualitative behavior as for ten concentrations. For the NN, the accuracy decreases from 97\,\% at 1.1\,\%\,\isotope[13]{C} to 67--73\,\% between 3.0\,\% and 5.0\,\%\,\isotope[13]{C}, and the errors are confined almost entirely to neighboring concentrations. With the wider accepted ranges, the edge effect at 5.0\,\%\,\isotope[13]{C} is much weaker than for ten concentrations (70\,\% compared with 27\,\%). For power-law fitting, the accuracy drops from 94\,\% at 1.1\,\%\,\isotope[13]{C} to 43--53\,\% for 3.0\,\%\,\isotope[13]{C} and above, the errors extend beyond neighboring concentrations, and 31\,\% of the 5.0\,\%\,\isotope[13]{C} signals are again overestimated beyond the investigated range. Maximum-likelihood classification again assigns these signals to its open-ended highest class, reaching 75\,\% at 5.0\,\%\,\isotope[13]{C}, while its accuracies of 48--56\,\% at 3.0 and 4.0\,\%\,\isotope[13]{C} remain close to those of power-law fitting (\textcolor{black}{Fig.\,\ref{fig:ml_t2} in the SI}).

The NN outperforms both $T_2$-based approaches at all noise levels studied ($\sigma=0$--$0.10$), although the advantage decreases with increasing noise, from 21--22 to 11--16 percentage points relative to power-law fitting and from 16--17 to 7--9 percentage points relative to maximum-likelihood classification (\textcolor{black}{Sec.\,\ref{sec:noisy_signals} in the SI}). While the accuracies of both $T_2$-based approaches are nearly independent of $\sigma$, the NN's accuracy decreases gradually, consistent with noise progressively masking the fine modulation features the NN exploits.

\section*{Summary and Discussion}
We investigated whether the \isotope[13]{C} concentration in diamond can be inferred directly from NV center Hahn-echo signals. The motivation is that the NV coherence time $T_2$ is strongly affected by the surrounding \isotope[13]{C} nuclear spin bath and follows an approximately inverse dependence on the \isotope[13]{C} concentration, $T_2\propto1/c$. This provides a direct connection between the NV coherence signal and its surrounding spin environment.

Using the disjoint-cluster approach, we generated 10,000 simulated decoherence signals corresponding to 10 different \isotope[13]{C} concentrations ranging from 0.5\,\% to 5.0\,\%, at magnetic fields between 40\,G and 60\,G, and trained a 1D convolutional NN to infer the concentration from the time-domain signals. Its accuracy is nearly the same as that of a network trained on signals at a single magnetic field of 50\,G (57.2\,\% compared with 57.0\,\% for ten concentrations, and 79.3\,\% compared with 79.9\,\% for five concentrations, at $\sigma=0.04$), indicating that the NN does not rely on a specific Larmor frequency. 

The simulations reproduce the expected dependence, with $T_2\propto c^{-1.07\pm0.03}$. However, the spread of $T_2$ across bath realizations causes the $T_2$ distributions of neighboring concentrations to increasingly overlap at higher concentrations, which limits the performance of any method relying on $T_2$ alone. The full decoherence signals, in contrast, contain additional information in the form of complex modulation features arising from the nuclear spin bath. We also found that including Ramsey ($T_2^*$) signals as an additional NN input did not further improve the accuracy, as these signals decay much faster and exhibit more complex behavior at higher \isotope[13]{C} concentrations.

The NN therefore provides an advantage over both $T_2$-based approaches used here. For 10 different concentrations with noisy signals ($\sigma=0.04$), the NN achieved an overall accuracy of 57.2\,\%, compared to 41.9\,\% using power-law fitting and 46.9\,\% using maximum-likelihood classification (62.1\,\%, 40.8\,\%, and 45.1\,\% for noise-free signals). Reducing the resolution to five concentrations increased the accuracy to 79.3\,\% for the NN, 63.9\,\% for power-law fitting, and 70.4\,\% for maximum-likelihood classification. 
Maximum-likelihood classification thus improves on power-law fitting by about 5 percentage points, but this gain arises almost entirely at the highest concentration, where it assigns to 5.0\,\%\,\isotope[13]{C} the signals that power-law fitting assigns outside the investigated range. At all other concentrations, its accuracy remains close to that of power-law fitting.

Improving the conversion from $T_2$ to concentration therefore does not overcome the limit set by the overlapping $T_2$ distributions, and maximum-likelihood classification remains 9--17 percentage points below the NN, although its decision boundaries are optimized directly for the discrete concentrations.
The errors of the NN and power-law fitting also differ in character. NN errors are almost exclusively confined to neighboring concentrations, whereas power-law fitting errors are broader, spanning several concentrations, and systematically biased toward overestimating high concentrations. These results indicate that the advantage of the NN stems from its ability to extract information from the full decoherence signal, including complex features that are difficult to capture with a conventional analytical model. Conversely, for a simple exponential decay without such modulations, envelope fitting would likely be sufficient, and an NN would provide little or no advantage. The modulations, however, reflect the coupling of the NV center to nearby strongly coupled \isotope[13]{C} nuclei, which can serve as qubits for multi-qubit gates in NV-based quantum registers, so that the information they carry may also be of practical value for quantum information processing.

Beyond the improved accuracy, the NN approach requires no analytical model of the signal. Power-law fitting relies on two assumptions, the functional form of the decay envelope and the dependence of $T_2$ on the \isotope[13]{C} concentration. Maximum-likelihood classification removes the second assumption by learning the $T_2$ distributions directly from the training data, but it still reduces each signal to $T_2$ and therefore relies on the envelope description. The stretched-exponential envelope arises from a semiclassical description of the spin bath and does not capture quantum effects, such as coherent modulations from strongly coupled nuclei, which are present in some of our signals. The NN, in contrast, learns the relation between the signal and the concentration directly from the data, without an explicit model. This makes the approach applicable to other complex quantum systems in which an analytical description of the signal is difficult or unavailable.
%

The results demonstrate the potential of deep-learning-based quantum sensing to characterize nuclear-spin environments. Since the NN is trained as a regressor, it provides a continuous estimate of the concentration and can interpolate between the training concentrations, which is essential for applying it to samples whose concentration is not known in advance. Looking ahead, the approach could be extended to experimental NV measurements, where an NN trained on simulated signals could be applied to measured decoherence curves to infer the \isotope[13]{C} concentration. Such an approach may provide a fast and automated alternative to envelope fitting for characterizing the spin environment of NV centers in diamond. This is particularly relevant as quantum technologies scale to many qubits, where the automated characterization and calibration of individual qubits and their environments is becoming increasingly important.
\normalsize

\section*{Acknowledgements}
We thank I.\,Kuprov and J.\,W.\,Rosenberg for insightful discussions. We also thank A.\,Vasilev for valuable assistance with high-performance computing (HPC) and N.\,Aharon for proofreading the manuscript. 
A.F.\,is the incumbent of the Elaine Blond Career Development Chair in Perpetuity. This research was supported by a research grant from Ruth and Uriel Arnon, Israel.  This research is made possible in part by the historic generosity of the Harold Perlman Family. 


\section*{Supplementary Information}
\textcolor{black}{Contents: Signal analytical derivation (\ref{sec:signal_derivation}); Noise-free signals and results (\ref{sec:simulated_signals}); Dataset generation and neural-network training (\ref{sec:NN}); Envelope fitting (\ref{sec:envelope_fitting}); Regression vs. classification (\ref{sec:classification}); Noisy signals and noise dependence (\ref{sec:noisy_signals}); Disjoint cluster algorithm convergence (\ref{sec:disjoint_convergence}); Comparison with the cluster-correlation expansion (\ref{sec:cce_vs_disjoint}); Ramsey signals (\ref{sec:ramsey_signals}). 
}


\clearpage


\normalsize
\clearpage
\setcounter{figure}{0}
\setcounter{equation}{0}
\renewcommand\thesubsection{\arabic{subsection}}

\renewcommand{\thesection}{S\arabic{section}}
\renewcommand{\thesubsection}{\thesection.\arabic{subsection}}   
\renewcommand{\thetable}{S\arabic{table}}
\renewcommand{\thefigure}{S\arabic{figure}}
\renewcommand{\theequation}{S\arabic{equation}}
\counterwithout*{equation}{section}

\makeatother

\def\arraystretch{1} 

\newpage
\onehalfspacing 
\newpage


\clearpage
\thispagestyle{empty}
\vspace*{\stretch{1}}
\begin{center}
  {\Huge\bfseries Supplementary Information}
\end{center}
\vspace*{\stretch{4}}
\clearpage
\clearpage
\tableofcontents

\clearpage
\section{Signal analytical derivation}\label{sec:signal_derivation}

\subsection*{NV ground-state Hamiltonian}
The negatively charged NV center consists of a substitutional nitrogen atom adjacent to a lattice vacancy. Its electronic ground state is a spin triplet ($S=1$), with spin sublevels $m_s=0,\pm1$ along the NV symmetry axis ($z$)\,\cite{Doherty2013}. The ground-state Hamiltonian of the NV electron spin coupled to \isotope[13]{C} nuclear spins in an external magnetic field $\boldsymbol{B}$ is
\begin{equation}
\hat{\mathcal{H}} = \Delta_{\mathrm{gs}} S_z^2 + \gamma_e \boldsymbol{B}\cdot\boldsymbol{S} + \sum_{n}\boldsymbol{S}\cdot\bm{A}^{n}\cdot\bm{I}^{n} - \gamma_{\isotope[13]{C}} \sum_{n}\boldsymbol{B}\cdot\bm{I}^{n} + \sum_{n>m}\bm{I}^{n}\bm{D}^{nm}\bm{I}^{m} 
\label{eq:H_full}
\end{equation}
where $\Delta_{\mathrm{gs}} = 2\pi\times2.87$\,GHz is the zero-field splitting, $\gamma_e = 2\pi\times28$\,GHz/T and $\gamma_{\isotope[13]{C}} = 2\pi\times10.705$\,MHz/T are the electron and \isotope[13]{C} gyromagnetic ratios, $\bm{A}^{n}$ is the hyperfine tensor of nucleus $n$, and $\bm{D}^{nm}$ is the dipolar coupling tensor between carbons $n$ and $m$ (Eq.\,\ref{dipolar_tensor} in the main text). The zero-field splitting, caused by the spin--spin interaction of the two unpaired electrons, separates $m_s=0$ from the degenerate $m_s=\pm1$ states at zero field. A magnetic field along the NV axis lifts this degeneracy through the Zeeman term, so that the $m_s=\pm1$ levels lie at $\Delta_{\mathrm{gs}}\pm\gamma_e B$. At the fields used here (40--60\,G), $\gamma_e B \approx 2\pi\times(112\text{--}168)$\,MHz, so the $|0\rangle\leftrightarrow|{-1}\rangle$ transition is well separated from $|0\rangle\leftrightarrow|{+1}\rangle$ and can be addressed selectively with a resonant microwave field. The NV spin is initialized into $m_s=0$ and read out by optical excitation, owing to spin-dependent intersystem crossing. In the following, we restrict the NV to the $\{|0\rangle,|{-1}\rangle\}$ subspace and work in the frame rotating at the resonant microwave frequency, namely $\Delta_{\mathrm{gs}}-\gamma_e B$.

\subsection*{Hahn-echo signal}
Here we show the analytical derivation for the Hahn echo ($\pi/2 - \tau-\pi-\tau-\pi/2$) pulse sequence for the case of an NV center electron spin coupled to \isotope[13]{C} nuclear spins.
The evolution of \isotope[13]{C} nuclear spins ($I=1/2$) is conditioned on the state of the NV electron spin. When the NV is in $m_{s}=\pm1$, it induces an effective magnetic field on each carbon atom, thereby changing its quantization axis. When the NV is in $m_{s}=0$, the carbons are unaffected, and their quantization axis is parallel to the external magnetic field $B_0$. Since this effective magnetic field depends on the position of each nuclear spin relative to the NV electron spin, every carbon acquires a different Larmor frequency. We use the secular approximation since the $S_x$ and $S_y$ terms of the NV oscillate at GHz rates and therefore average out over the interaction time, and flip-flop events due to the interaction with the carbons are less probable (MHz regime). 
The Hamiltonian of an NV coupled to $N_c$ carbons, in the rotating frame of the NV, is

\begin{equation*}
\hat{\mathcal{H}}=\sum_{n=1}^{N_c}\left[-\gamma_{\isotope[13]{C}}B_zI_z^{n}
+A_{zz}^{n}S_zI_z^{n}+A_{zx}^{n}S_zI_x^{n}+A_{zy}^{n}S_zI_y^{n}\right]
+\sum_{n>m}\bm{I}^{n}\bm{D}^{nm}\bm{I}^{m}
\end{equation*}
We work in the $m_s=\{0,-1\}$ subspace, where
\begin{equation*}
S_z=\begin{pmatrix}0&0\\0&-1\end{pmatrix}
\end{equation*}
Thus, with $\hbar=1$, $\omega_c=-\gamma_{\isotope[13]{C}}B_z$, and denoting $|1\rangle\equiv|m_s=-1\rangle$ for convenience,
the Hamiltonian can also be written as
\begin{align*}
\mathcal{H}={}&\left(|0\rangle\langle0|+|1\rangle\langle1|\right)
\Big(\sum_n\omega_cI_z^{n}+\sum_{n>m}\bm{I}^{n}\bm{D}^{nm}\bm{I}^{m}\Big)
\nonumber\\
&-|1\rangle\langle1|\sum_n\left(A_{zz}^{n}I_z^{n}+A_{zx}^{n}I_x^{n}+A_{zy}^{n}I_y^{n}\right)
\nonumber\\
={}&|0\rangle\langle0|\otimes H_0+|1\rangle\langle1|\otimes H_1
\end{align*}
with
\begin{align*}
H_0&=\sum_n\omega_cI_z^{n}+\sum_{n>m}\bm{I}^{n}\bm{D}^{nm}\bm{I}^{m}\\
H_1&=\sum_n\left(\omega_cI_z^{n}-A_{zz}^{n}I_z^{n}-A_{zx}^{n}I_x^{n}-A_{zy}^{n}I_y^{n}\right)
+\sum_{n>m}\bm{I}^{n}\bm{D}^{nm}\bm{I}^{m}
\end{align*}

In the Hahn-echo pulse sequence, we first initialize the electron spin to the $|0\rangle$ state and apply a $\pi/2$ pulse to bring it to the superposition state
$\frac{1}{\sqrt2}\left(|0\rangle+|1\rangle\right)$.
The \isotope[13]{C} nuclear spins' state is described by the density matrix $\rho_{\mathrm{bath}}=P$, where $P$ is a
$2^{N_c}\times2^{N_c}$ matrix. Overall, 
\begin{equation*}
\rho_0=\rho_{\mathrm{NV}}\otimes\rho_{\mathrm{bath}}
=\frac12\begin{pmatrix}1&1\\1&1\end{pmatrix}\otimes P
=\frac12\begin{pmatrix}P&P\\P&P\end{pmatrix}
\end{equation*}
The propagator of a free evolution time $\tau$, during the Hahn-echo pulse sequence, is
\begin{align*}
U_\tau&=e^{-i\mathcal{H}\tau}
=|0\rangle\langle0|\otimes\underbrace{e^{-iH_0\tau}}_{U_0}
+|1\rangle\langle1|\otimes\underbrace{e^{-iH_1\tau}}_{U_1}
=\begin{pmatrix}U_0&0\\0&U_1\end{pmatrix}
\end{align*}
In what follows, we omit the tensor product sign for convenience. The evolution during the
Hahn-echo sequence, with an ideal (hard) $\pi$ pulse
$R_\pi=|0\rangle\langle1|+|1\rangle\langle0|$, is
\begin{align*}
U&=U_\tau R_\pi U_\tau\nonumber\\
&=\left(|0\rangle\langle0|U_0+|1\rangle\langle1|U_1\right)
\left(|0\rangle\langle1|+|1\rangle\langle0|\right)
\left(|0\rangle\langle0|U_0+|1\rangle\langle1|U_1\right)\nonumber\\
&=|0\rangle\langle1|\,U_0U_1+|1\rangle\langle0|\,U_1U_0
\end{align*}
and since $(AB)^\dagger=B^\dagger A^\dagger$, we get
\begin{equation*}
U^\dagger=|1\rangle\langle0|\,U_1^\dagger U_0^\dagger+|0\rangle\langle1|\,U_0^\dagger U_1^\dagger
\end{equation*}
Thus, we obtain that the density matrix at the end of the sequence, just before the final $\pi/2$ pulse, is
\begin{align}
\rho(2\tau)&=U\rho_0U^\dagger\nonumber\\
&=\frac12\Big(|0\rangle\langle0|\,U_0U_1PU_1^\dagger U_0^\dagger
+|0\rangle\langle1|\,U_0U_1PU_0^\dagger U_1^\dagger\nonumber\\
&\qquad+|1\rangle\langle0|\,U_1U_0PU_1^\dagger U_0^\dagger
+|1\rangle\langle1|\,U_1U_0PU_0^\dagger U_1^\dagger\Big)\nonumber\\
&=\frac12\begin{pmatrix}
U_0U_1PU_1^\dagger U_0^\dagger & U_0U_1PU_0^\dagger U_1^\dagger\\[2pt]
U_1U_0PU_1^\dagger U_0^\dagger & U_1U_0PU_0^\dagger U_1^\dagger
\end{pmatrix}
\label{eq:rho}
\end{align}
As expected, the trace of $\rho(2\tau)$ is equal to one (using the cyclic permutation of the trace and $U_m^\dagger U_m=\mathbb{I}_{2^{N_c}}$)
\begin{equation*}
\mathrm{Tr}\left[\rho(2\tau)\right]
=\frac12\mathrm{Tr}\left[U_1^\dagger U_0^\dagger U_0U_1P+U_0^\dagger U_1^\dagger U_1U_0P\right]
=\mathrm{Tr}\left[P\right]=1
\end{equation*}
and the coherences are Hermitian conjugates of each other. The probability to
measure the $|+\rangle$ state is
\begin{align*}
p_{|+\rangle}&=\mathrm{Tr}\left[\left(|+\rangle\langle+|\otimes\mathbb{I}_{2^{N_c}}\right)\rho(2\tau)\right]\nonumber\\
&=\frac14\mathrm{Tr}\Big[U_0U_1PU_1^\dagger U_0^\dagger+U_0U_1PU_0^\dagger U_1^\dagger\nonumber\\
&\qquad\quad+U_1U_0PU_1^\dagger U_0^\dagger+U_1U_0PU_0^\dagger U_1^\dagger\Big]
\end{align*}
Using again cyclic permutations of the trace and $U_m^\dagger U_m=\mathbb{I}_{2^{N_c}}$ we get
\begin{align*}
p_{|+\rangle}&=\frac14\mathrm{Tr}\left[2P+U_0^\dagger U_1^\dagger U_0U_1P
+U_1^\dagger U_0^\dagger U_1U_0P\right]\nonumber\\
&=\frac12+\frac12\mathrm{Re}\left(\mathrm{Tr}\left[U_0^\dagger U_1^\dagger U_0U_1P\right]\right)\\
&=\frac{1+\mathrm{Re}\left(S(\tau)\right)}{2}
\label{eq:p_plus}
\end{align*}
where $S(\tau)=\mathrm{Tr}\left[U_0^\dagger U_1^\dagger U_0U_1P\right]$ is known as the pseudospin.
We used $\mathrm{Tr}[P]=1$ and the fact that the two remaining traces are
complex conjugates of each other, such that their sum is $2\,\mathrm{Re}[z]$.

For a polarized bath, the trace can be complex in general. Here, we use the maximally mixed (infinite-temperature) bath state $P=\mathbb{I}_{2^{N_c}}/2^{N_c}$ (see main text).
Then, we have
\begin{equation*}
p_{|+\rangle}=\frac12+\frac12\,\frac{1}{2^{N_c}}\,
\mathrm{Re}\left(\mathrm{Tr}\left[U_0^\dagger U_1^\dagger U_0U_1\right]\right)
\end{equation*}

In the simulations, the bath is divided into
clusters to reduce computational complexity\,\cite{Maze2008PRB}, and the pseudospins of the different clusters are multiplied. For a polarized bath ($P\neq\mathbb{I}_{2^{N_c}}/2^{N_c}$), multiplying the
signals based on $p_{|+\rangle}$ of the individual clusters does not give the correct
result. Instead, one must multiply the electron spin coherence based on $\rho(2\tau)$ (Eq.\,\ref{eq:rho}, after tracing out the carbons) and only then take their real part, and not the other way around. 
Overall this amounts to
\begin{equation}
p_{|+\rangle}=\frac12+\frac12\,\mathrm{Re}\prod_{i=1}^{N_{\mathrm{clus}}}{S}_i
\label{eq:signal}
\end{equation}
which corresponds to Eq.\,\ref{derived_signal_overall} of the main text, with $S_i=2^{-n_i}\,\mathrm{Tr}_i\!\left[U_{0}^{\dagger}U_{1}^{\dagger}U_{0}U_{1}\right]$ the normalized pseudospin of cluster $i$ and $S=\mathrm{Re}\prod_i S_i$ the signal defined there.

\subsection*{Non-interacting bath case}
It is instructive to consider the limit in which the interactions between the \isotope[13]C nuclei are neglected ($\bm{D}^{nm}=0$). In this case, the bath propagators factorize into single-nucleus propagators, $U_{m_s}=\bigotimes_n U_{m_s}^{(n)}$, and the trace in Eq.\,\ref{eq:signal} becomes a product of single-nucleus traces. The signal then takes the form
\begin{equation*}
p_{\left|+\right\rangle }=\frac{1}{2}+\frac{1}{2}\prod_{n=1}^{N_c}S_n
\end{equation*}
where the contribution of nucleus $n$ is given by\,\cite{Childress2006,Maze2008PRB}
\begin{equation}
S_n(\tau)=1-2\left|\hat{\boldsymbol{\omega}}_n^{(0)}\times\hat{\boldsymbol{\omega}}_n^{(-1)}\right|^2\sin^2\!\left(\frac{\omega_n^{(0)}\tau}{2}\right)\sin^2\!\left(\frac{\omega_n^{(-1)}\tau}{2}\right)
\label{eq:noninteracting}
\end{equation}
Here, $\boldsymbol{\omega}_n^{(m_s)}$ is the effective Larmor vector of nucleus $n$ when the NV is in $m_s$, with magnitude $\omega_n^{(m_s)}$ and direction $\hat{\boldsymbol{\omega}}_n^{(m_s)}$. For $m_s=0$, the nucleus precesses about the external field at the bare \isotope[13]C Larmor frequency, whereas for $m_s=-1$ the hyperfine field adds to the external field, so that $\boldsymbol{\omega}_n^{(-1)}$ is generally tilted and shifted with respect to $\boldsymbol{\omega}_n^{(0)}$.

Eq.\,\ref{eq:noninteracting} captures the origin of the collapses and revivals of the Hahn-echo signal. The modulation depth from each nucleus is set by $|\hat{\boldsymbol{\omega}}_n^{(0)}\times\hat{\boldsymbol{\omega}}_n^{(-1)}|^2$. The magnitude of this vector product depends on the misalignment between the quantization axes of the two NV states, and is largest for nuclei close to the NV and with a strong transverse hyperfine component. Since all nuclei share the same Larmor frequency $\omega^{(0)}$ in the case of $m_s=0$ (for a field aligned with the NV axis), we get that all the $S_n=1$ simultaneously at $\tau=2\pi k/\omega^{(0)}$, leading to full revivals at multiples of the \isotope[13]C Larmor period, and the signal collapses in between. Importantly, in this limit the revival peaks do not decay. The irreversible decay of the echo envelope arises only from the interactions between the nuclei\,\cite{Maze2008PRB}, which are included in our simulations through $\bm{D}^{nm}$.

\subsection*{Second-order corrections to the spin Hamiltonian}

Electron spin-flip terms, neglected in the secular approximation, are suppressed by the zero-field splitting $\Delta_{\mathrm{gs}}$ but contribute to second order in perturbation theory. Following Ref.\,\cite{Maze2008PRB} (Eqs.~(A3)--(A4)), these contributions are included by replacing the nuclear Zeeman and nuclear--nuclear terms with effective, $m_s$-dependent ones to obtain Eq.\,\ref{spin hamiltonian complex} of the main text where $\boldsymbol{g}^{\rm eff}_n=\mathbb{I}+\delta\boldsymbol{g}_n(m_s)$ and $\boldsymbol{D}^{\rm eff}_{nm}=\boldsymbol{D}_{nm}+\delta\boldsymbol{D}_{nm}(m_s)$, with

\begin{equation*}
\begin{aligned}
\delta\boldsymbol{g}_n(m_s)=(2-3|m_s|)\frac{\gamma_e}{\gamma_{\isotope[13]{C}}\Delta_{\mathrm{gs}}}
\begin{pmatrix}
A^n_{xx} & A^n_{xy} & A^n_{xz}\\
A^n_{yx} & A^n_{yy} & A^n_{yz}\\
0 & 0 & 0
\end{pmatrix}
\\[5mm]
\qquad
\delta\boldsymbol{D}_{nm}(m_s)=-\left(\frac{\gamma_{\isotope[13]{C}}}{\gamma_e}\right)^2\frac{\Delta_{\mathrm{gs}}}{2-3|m_s|}\,\delta\boldsymbol{g}_n^T(m_s)\,\delta\boldsymbol{g}_m(m_s)
\end{aligned}
\label{dg and dC}
\end{equation*}

This is equivalent to Eq.~(A4) of Ref.\,\cite{Maze2008PRB}. The term $\delta\boldsymbol{g}_n$ is an enhancement of the nuclear $g$-tensor caused by the transverse field, which makes the nuclear Larmor frequency position dependent and reduces the echo revivals\,\cite{Maze2008PRB,Childress2006}. The term $\delta\boldsymbol{D}_{nm}$ is an electron-mediated coupling between the nuclei, which depends on the distance of each nucleus from the NV center rather than on their mutual distance and can exceed the bare dipolar coupling for nuclei close to the NV center\,\cite{Maze2008PRB}. As in Ref.\,\cite{Maze2008PRB}, we neglect an additional term linear in $\boldsymbol{I}_n$ of order $|A|^2/\Delta_{\mathrm{gs}}$.

In all simulations, the magnetic field is aligned with the NV axis, $\boldsymbol{B}=B\hat{z}$. Since the third row of $\delta\boldsymbol{g}_n$ vanishes, $\boldsymbol{B}\cdot\delta\boldsymbol{g}_n=0$ and the $g$-tensor enhancement does not contribute, while the electron-mediated coupling $\delta\boldsymbol{D}_{nm}$ remains. 


\subsection*{Disjoint-cluster grouping algorithm}
The Hahn-echo signal is computed with the disjoint-cluster method of Ref.\,\cite{Maze2008PRB}. The \isotope[13]{C} nuclei are partitioned into disjoint groups of at most $g$ nuclei, the inter-group couplings are neglected, and the echo signal is the product of the signals of the individual groups, $S(\tau)\approx\prod_k S_k(\tau)$. Each group is simulated exactly together with the NV electron spin, governed by the Hamiltonian in Eq.\,\ref{spin hamiltonian complex}, with the NV prepared in $m_s=0$, the nuclei in the maximally mixed state, and ideal instantaneous pulses on resonance.
\\
The groups are constructed with the grouping algorithm of Ref.\,\cite{Maze2008PRB}, in which pairs of nuclei are added to groups in descending order of their coupling strength, here defined as
\begin{equation*}
\mathcal{C}(i,j)=\max_{m_s\in\{0,-1\}}\sqrt{\left(D^{{\rm eff},ij}_{xx}\right)^2+\left(D^{{\rm eff},ij}_{yy}\right)^2+\left(D^{{\rm eff},ij}_{zz}\right)^2}
\end{equation*}
All simulations use $g=6$. Convergence with respect to $g$, quantified by $\delta S_g^2=T^{-1}\int_0^T[S_g(t)-S_{g-1}(t)]^2dt$\,\cite{Maze2008PRB}, is shown in Fig.\,\ref{convergence_dSg} for \isotope[13]{C} concentrations of 1.1\% and 5\% (highest concentration used in this work).

\subsection*{Simulation parameters}
The \isotope[13]{C} nuclei are placed on the diamond lattice ($a=0.3567$~nm) within a sphere of radius $14a\approx5.0$~nm centered on the vacancy ($\approx8.3\times10^4$ lattice sites). Each carbon site is occupied by \isotope[13]{C} independently with probability $c$, giving on average $\approx410$ ($c=0.5\%$) to $\approx4{,}100$ ($c=5\%$) nuclei. The free-evolution time on each side of the $\pi$ pulse is sampled at 6000 points for $\tau\in[0,1]$~ms. As described in the main text, the three first-shell sites are always occupied by \isotope[12]{C}. Their coupling is dominated by the Fermi contact term\,\cite{Felton2009, Gali2008} and is not captured by the point-dipole model used here\,\cite{Maze2008PRB}. Since each site is occupied independently, this restriction does not change the \isotope[13]{C} concentration of the remaining bath. The fraction of NV centers excluded in this way is $1-(1-c)^3$, ranging from 1.5\% at $c=0.5\%$ to 14.3\% at $c=5\%$.

\clearpage
\section{Noise-free signals and results}\label{sec:simulated_signals}
In the main text, all results are presented for signals with added Gaussian noise ($\sigma=0.04$) as discussed in Sec.\,\ref{sec:noisy_signals}. Here, we present the corresponding results for noise-free signals ($\sigma=0$), using the same datasets, network architecture, training procedure, and accepted ranges (Sec.\,\ref{sec:NN}).

\begin{figure}[ht!]
     \centering
        \includesvg[width=1.0\textwidth]{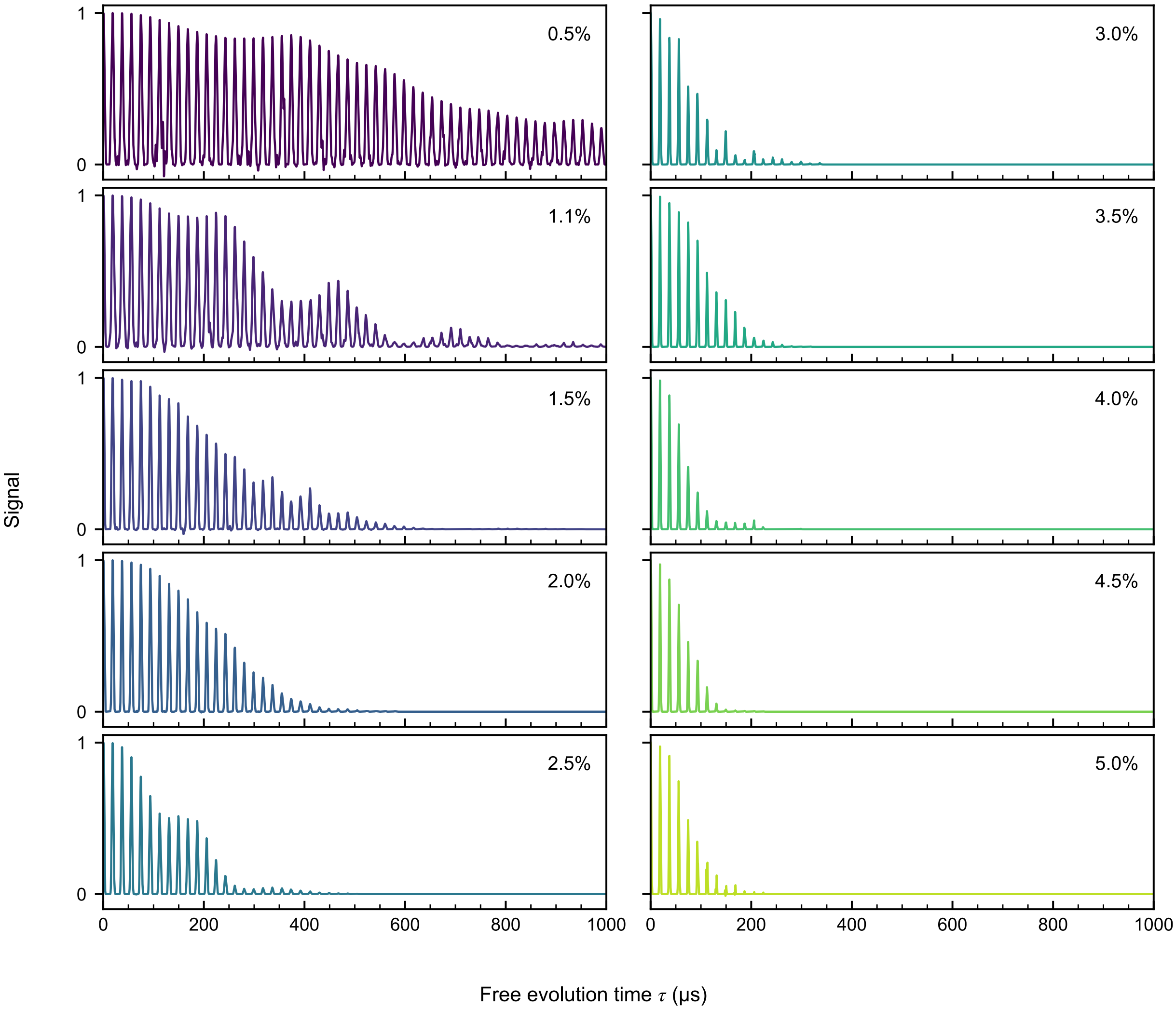}
     \hspace{0cm}
\caption{\footnotesize \textbf{Simulated Hahn-echo signals.} Noise-free simulated Hahn-echo signals for the ten 
concentrations (0.5--5.0\%), each from a different random 
\isotope[13]{C} configuration.}
\label{clean_signals_figure}
\end{figure}

Figure\,\ref{clean_signals_figure} shows typical noise-free Hahn-echo signals for each of the ten concentrations, each from a different random \isotope[13]{C} configuration. All signals exhibit collapses and revivals at the \isotope[13]{C} Larmor period ($\sim$16--23\,\textmu s for 40--60\,G). As the concentration increases, the revival envelope decays faster, from coherence persisting beyond 1\,ms at 0.5\,\% to decay within $\sim$200\,\textmu s at 3.0--5.0\,\%. At low concentrations, the envelope often deviates strongly from a smooth decay, as seen in the coherent modulation of the 1.1\,\% signal around 400--500\,\textmu s, caused by a few strongly coupled \isotope[13]{C} nuclei. At high concentrations, the signals contain only a few revivals and become visually similar, illustrating why neighboring concentrations are increasingly difficult to distinguish.

\begin{figure}[ht!]
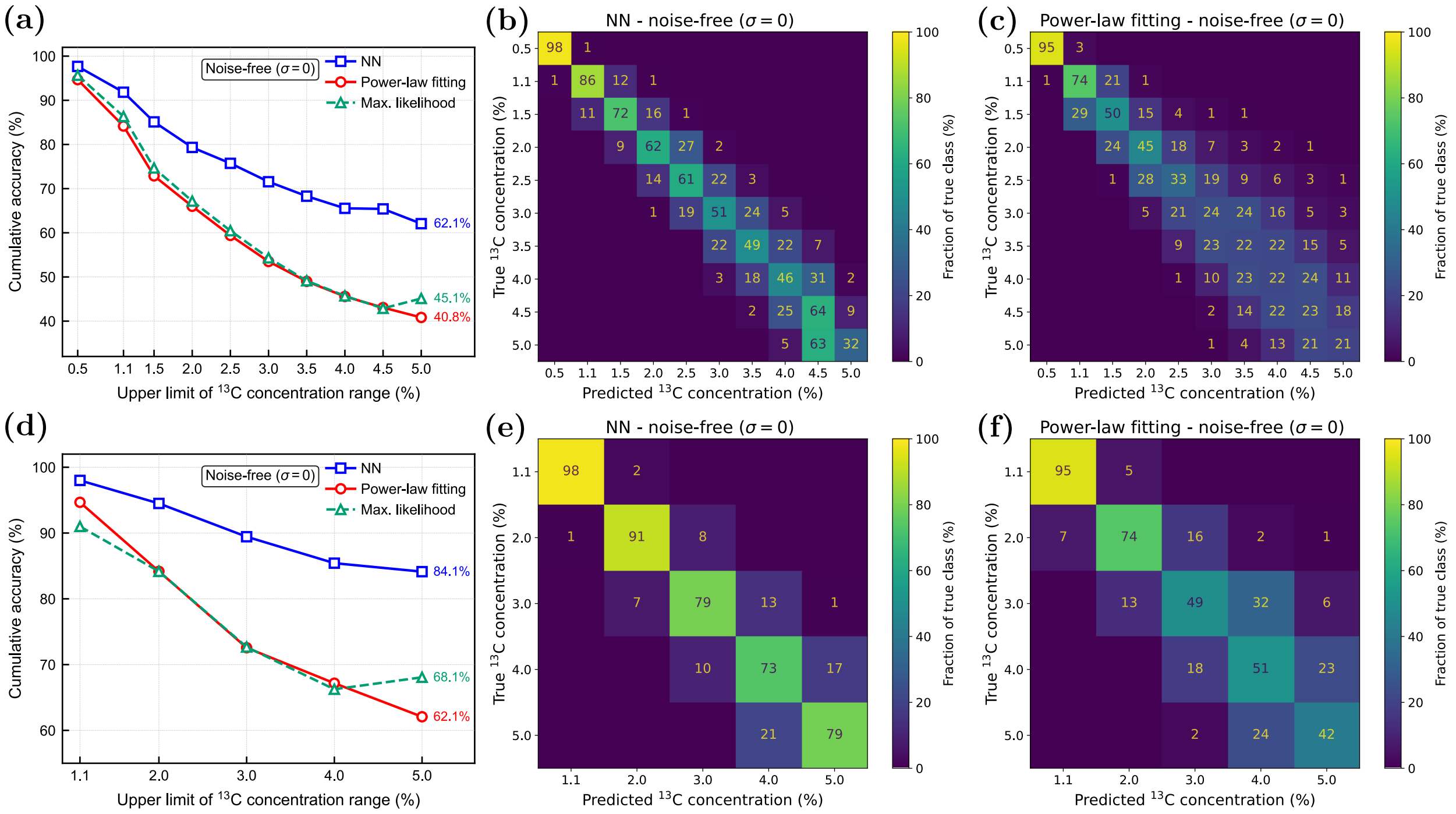

     \centering
    \begin{subfigure}[b]{0.33\textwidth}  
\phantomsubcaption{}\label{cumulative_accuracy_10c_sig00}
    \stackinset{l}{0pt}{t}{-0.4cm} {\footnotesize\textbf{(a)}}
    {\includesvg[width=1.0\linewidth]{Figures_SI/accumulated_accuracy_10c_sig00_new.svg}}
  \end{subfigure}\hfill
\hspace{-1 mm}
    \begin{subfigure}[b]{0.33\textwidth}  
\phantomsubcaption{}\label{NN_confusion_10c_sig00}
    \stackinset{l}{0pt}{t}{0pt}{\footnotesize\textbf{(b)}}%
    {\includesvg[width=1.0\linewidth]{Figures_SI/NN_confusion_10c_sig00.svg}}
  \end{subfigure}
\hspace{-1 mm}
    \begin{subfigure}[b]{0.33\textwidth}  
\phantomsubcaption{}\label{fitting_confusion_10c_sig00}
    \stackinset{l}{0pt}{t}{0pt}{\footnotesize\textbf{(c)}}%
    {\includesvg[width=1.0\linewidth]{Figures_SI/fitting_confusion_10c_sig00.svg}}
  \end{subfigure}

    
    \begin{subfigure}[b]{0.33\textwidth}  
\phantomsubcaption{}\label{cumulative_accuracy_5c_sig00}
    \stackinset{l}{0pt}{t}{-0.4cm} {\footnotesize\textbf{(d)}}
    {\includesvg[width=1.0\linewidth]{Figures_SI/accumulated_accuracy_5c_sig00_new.svg}}
  \end{subfigure}\hfill
\hspace{-1 mm}
    \begin{subfigure}[b]{0.33\textwidth}  
\phantomsubcaption{}\label{NN_confusion_5c_sig00}
    \stackinset{l}{0pt}{t}{0pt}{\footnotesize\textbf{(e)}}%
    {\includesvg[width=1.0\linewidth]{Figures_SI/NN_confusion_5c_sig00.svg}}
  \end{subfigure}
\hspace{-1 mm}
    \begin{subfigure}[b]{0.33\textwidth}  
\phantomsubcaption{}\label{fitting_confusion_5c_sig00}
    \stackinset{l}{0pt}{t}{0pt}{\footnotesize\textbf{(f)}}%
    {\includesvg[width=1.0\linewidth]{Figures_SI/fitting_confusion_5c_sig00.svg}}
  \end{subfigure}

  \vspace{-0.3cm}
  \caption{\footnotesize{\textbf{Concentration estimation for noise-free signals.} Same as Fig.\,\ref{accumulated_accuracy_with_noise} of the main text, but for signals without added noise ($\sigma=0$). (a)--(c) Ten concentrations (0.5--5.0\%): (a) cumulative accuracy of the NN, power-law fitting, and maximum-likelihood classification from $T_2$ (Sec.\,\ref{sec:ml_t2}), and confusion matrices for (b) the NN and (c) power-law fitting. Over the full range, the NN exceeds power-law fitting by about 21 and maximum-likelihood classification by about 17 percentage points. (d)--(f) Same for five concentrations (1.1--5.0\%), with gaps of about 22 and 16 percentage points, respectively. As in the main text, predictions of power-law fitting falling outside all accepted ranges are not shown.
}}
  \label{confusion_matrices}
  \vspace{-0.4cm}
\end{figure}

\clearpage
The performance of the NN and power-law fitting for noise-free signals is shown in Fig.\,\ref{confusion_matrices}. For ten concentrations (Fig.\,\ref{cumulative_accuracy_10c_sig00}), the NN reaches an overall accuracy of 62.1\,\%, compared with 40.8\,\% for power-law fitting and 45.1\,\% for maximum-likelihood classification from $T_2$ (Sec.\,\ref{sec:ml_t2}), i.e., improvements of $\sim$21 and $\sim$17 percentage points, respectively.


The confusion matrices (Figs.\,\ref{NN_confusion_10c_sig00} and \ref{fitting_confusion_10c_sig00}) show the same behavior as for noisy signals (depicted in the main text). The NN predictions are concentrated in a narrow band around the diagonal, with an accuracy decreasing from 98\,\% at 0.5\,\%\,\isotope[13]{C} to 46--64\,\% between 3.0\,\% and 4.5\,\%, and with most errors assigned to neighboring concentrations. At 5.0\,\%, the edge of the training range, most predictions are again pulled toward 4.5\,\%. Power-law fitting shows a broader spread of errors, with diagonal values of only $\sim$20--25\,\% above 3.0\,\%, and a substantial fraction of the high-concentration signals is overestimated beyond the investigated range (e.g., $\sim$40\,\% of the 5.0\,\% signals). Maximum-likelihood classification shows the same behavior as for $\sigma=0.04$ (Sec.\,\ref{sec:ml_t2}) as it reaches 65\,\% at 5.0\,\% but otherwise remains close to power-law fitting (Fig.\,\ref{ml_t2_10c_sig00}). For five concentrations (Fig.\,\ref{cumulative_accuracy_5c_sig00}), the NN reaches 84.1\,\%, compared with 62.1\,\% for power-law fitting and 68.1\,\% for maximum-likelihood classification, improvements of $\sim$22 and $\sim$16 percentage points, respectively. The NN confusion matrix (Fig.\,\ref{NN_confusion_5c_sig00}) is almost entirely confined to the diagonal and its nearest neighbors, with accuracies of 73--98\,\%, whereas power-law fitting (Fig.\,\ref{fitting_confusion_5c_sig00}) drops to 42--51\,\% for 3.0\,\% and above, similar to maximum-likelihood classification (Fig.\,\ref{ml_t2_5c_sig00}). Compared with the noisy case in the main text, the NN accuracy is about 5 percentage points higher for both concentration sets, while the accuracies of power-law fitting and maximum-likelihood classification are nearly unchanged, consistent with the noise dependence shown in Fig.\,\ref{accuracy_vs_noise}.

\begin{figure}[h!]
  \centering

  \begin{subfigure}[t]{1.0\textwidth}  
    \phantomsubcaption\label{MSE_5_sig00}
    \stackinset{l}{0pt}{t}{0pt}{\footnotesize\textbf{(a)}}%
      {\includegraphics[width=\linewidth]{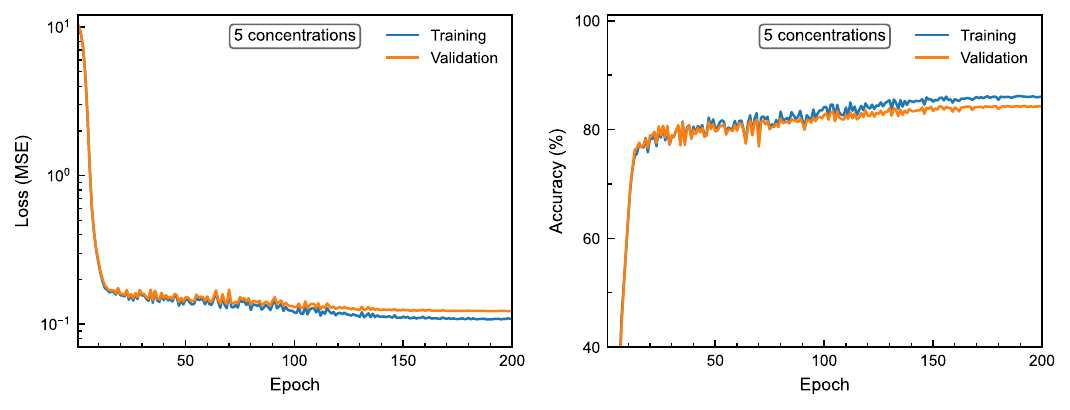}}
  \end{subfigure}
  
  \vspace{-0.1cm}
  
  \begin{subfigure}[t]{1.0\textwidth}  

    \phantomsubcaption\label{MSE_10_sig00}
    \stackinset{l}{0pt}{t}{0pt}{\footnotesize\textbf{(b)}}%
      {\includegraphics[width=\linewidth]{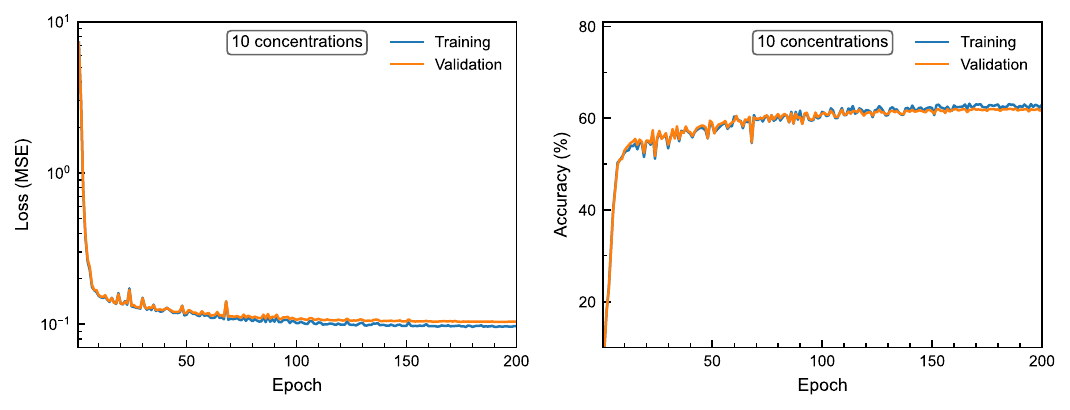}}
  \end{subfigure}

  \vspace{-0.3cm}
      \caption{\footnotesize{\textbf{NN training for noise-free signals.} Same as Fig.\,\ref{MSE_training} of the main text, but for noise-free data ($\sigma=0$). (a) Five and (b) ten \isotope[13]{C} concentrations. Accuracy is evaluated with the accepted ranges of Table\,\ref{tab:class_bounds}.}}
  \label{MSE_training_sig00}
  \vspace{-0.4cm}
\end{figure}

The corresponding training curves are shown in Fig.\,\ref{MSE_training_sig00}. As for noisy signals (see main text), the loss decreases by about two orders of magnitude within the first $\sim$25 epochs, and the validation accuracy plateaus at $\sim$84\,\% (five concentrations, Fig.\,\ref{MSE_5_sig00}) and $\sim$62\,\% (ten concentrations, Fig.\,\ref{MSE_10_sig00}). For five concentrations, the gap between training and validation accuracy increases slightly during the second half of training, reaching $\sim$2 percentage points. For ten concentrations, the training and validation curves nearly coincide throughout training.

\clearpage

\section{Dataset generation and neural-network training}\label{sec:NN}

For each realization, the magnetic field was drawn uniformly from 40--60\,G along the NV axis, so that the \isotope[13]{C} Larmor frequency, which sets the revival times, varies across the dataset. For comparison, we also generated a dataset of the same size at a fixed field of 50\,G and obtained similar accuracies (discussed in the main text). The signals were generated on a high-performance computing (HPC) cluster, with jobs running in parallel, substantially reducing the computation time compared with a single workstation.

The NN architecture is shown in Fig.\,\ref{NN_schemes} of the main text and detailed in Table\,\ref{tab:cnn_arch}. For multiple channels, the 1D convolution of the main text generalizes to
\begin{equation*}
y_{c,j}=g\Big(b_c+\sum_{c'}\sum_{l=0}^{k-1} w_{c,c',l}\, x_{c',sj+l}\Big)
\end{equation*}
where $c$ labels the output channel and the sum runs over all input channels $c'$.

\begin{table}[h!]
\centering
\footnotesize
\begin{tabular}{lcccc}
\hline
Layer & Kernel $k$ & Stride $s$ & Output length & Channels \\
\hline
Input & -- & -- & 6000 & 1 \\
Conv 1 + BN + ReLU & 51 & 2 & 3000 & 16 \\
Max pool & 2 & 2 & 1500 & 16 \\
Conv 2 + BN + ReLU & 15 & 2 & 750 & 32 \\
Max pool & 2 & 2 & 375 & 32 \\
Conv 3 + BN + ReLU & 7 & 2 & 188 & 64 \\
Adaptive avg pool & -- & -- & 16 & 64 \\
FC + ReLU + dropout & -- & -- & 256 & -- \\
FC + ReLU & -- & -- & 64 & -- \\
FC (linear) & -- & -- & 1 & -- \\
\hline
\end{tabular}
\caption{\footnotesize{1D CNN architecture. Convolutions use zero padding of $\lfloor k/2 \rfloor$.}}
\label{tab:cnn_arch}
\end{table}

In training the NN, we used an initial learning rate of $5\times10^{-5}$, weight decay of $10^{-4}$, a batch size of 300, and 200 epochs, with a cosine annealing schedule\,\cite{Loshchilov2016} over the full run ($T_{\max}=200$ epochs) down to a minimum learning rate of $10^{-6}$. For each concentration, the first 700 signals were used for training and the remaining 300 for validation. The network architecture was selected among several candidates (including fully connected networks) based on validation performance.
A comparison with a network trained as a classifier, and a test of interpolation to concentrations not included in the training set, are presented in Sec.\,\ref{sec:classification}. Noise (Eq.\,\ref{eq:noise}) was added once to each simulated signal before training, so that the training and validation sets consist of fixed noisy realizations, and a separate network was trained for each noise level. During training, the model was saved whenever the validation loss decreased relative to the previous epoch. For all networks reported, the retained model was obtained in the final epochs of training (epoch $\geq$195), and its validation loss lies within 0.5\,\% of the minimum validation loss over all epochs (1.3\,\% for ten concentrations at $\sigma=0.10$). 

No separate test set was used, and all reported accuracies are evaluated on the validation set. Two forms of selection could bias these accuracies. First, selecting a model based on the validation loss can favor an epoch that happens to perform well on the validation set. As described above, this effect is negligible here, since the retained models were obtained in the final epochs of training, so that effectively the final model is reported. Moreover, the training curves (Fig.\,\ref{MSE_training} in the main text and Fig.\,\ref{MSE_training_sig00}) show that the validation loss and accuracy plateau without degrading at late epochs, and that the gap between training and validation remains small and stable (at most $\sim$2 percentage points in accuracy), indicating that the network generalizes to unseen signals rather than memorizing the training set. Second, the architecture itself was selected among a few candidates based on validation performance. 


To test for this, we applied the trained noise-free network, without retraining, to an independent set of 3,940 CCE-simulated signals not used for training or model selection (Sec.\,\ref{sec:cce_vs_disjoint}). The comparable accuracy (58.7\,\% compared with 62.1\,\%) indicates that the reported performance is not an artifact of model selection on the validation set.

A prediction is counted as accurate when it lies within the window listed in Table\,\ref{tab:class_bounds} for its true concentration. 

\begin{table}[h!]
\centering
\footnotesize
\begin{tabular}{cc@{\hspace{1.2cm}}cc}
\hline
\multicolumn{2}{c}{Five concentrations} & \multicolumn{2}{c}{Ten concentrations} \\
True (\%) & Accepted range (\%) & True (\%) & Accepted range (\%) \\
\hline
1.1 & 0.60--1.55 & 0.5 & 0.25--0.75 \\
2.0 & 1.55--2.50 & 1.1 & 0.85--1.30 \\
3.0 & 2.50--3.50 & 1.5 & 1.30--1.75 \\
4.0 & 3.50--4.50 & 2.0 & 1.75--2.25 \\
5.0 & 4.50--5.50 & 2.5 & 2.25--2.75 \\
    &            & 3.0 & 2.75--3.25 \\
    &            & 3.5 & 3.25--3.75 \\
    &            & 4.0 & 3.75--4.25 \\
    &            & 4.5 & 4.25--4.75 \\
    &            & 5.0 & 4.75--5.25 \\
\hline
\end{tabular}
\caption{\footnotesize{Accepted prediction ranges used to evaluate accuracy for each true \isotope[13]{C} concentration. A prediction is counted as accurate when it lies strictly within the range of its true concentration.}}
\label{tab:class_bounds}
\end{table}

\clearpage
\section{Envelope fitting}\label{sec:envelope_fitting}

\begin{figure}[ht!]
     \centering
        \includesvg[width=0.7\textwidth]{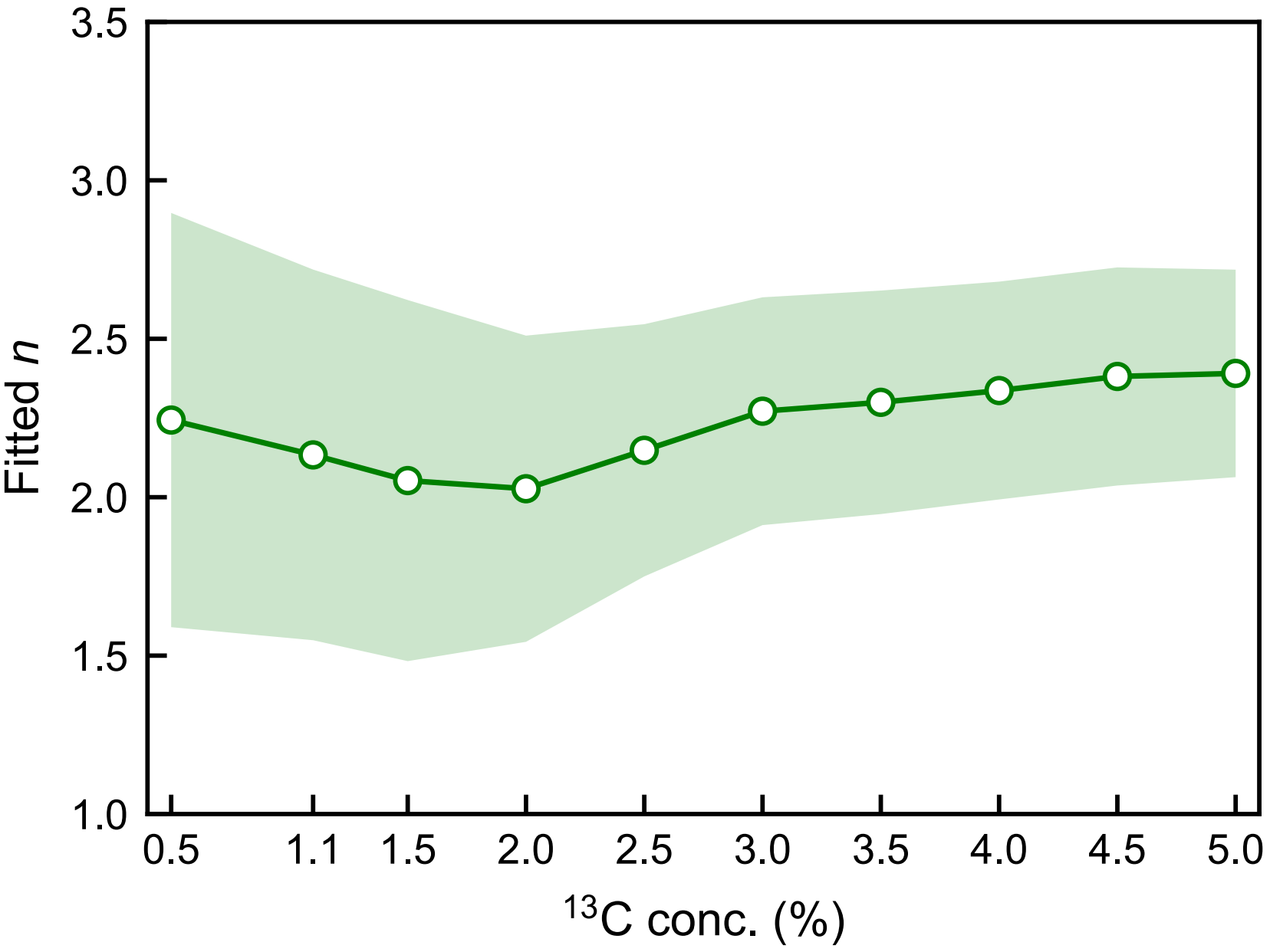}
     \hspace{0cm}
    \caption{\footnotesize{\textbf{Fitted exponent versus $^{13}$C concentration.} Mean stretching exponent $n$ obtained by fitting the revival envelope of the simulated Hahn-echo signals with $\exp[-(2\tau/T_2)^n]$, as a function of the $^{13}$C concentration. Error bars denote the standard error of the mean over $N=1{,}000$ signals per concentration (smaller than the markers), and the shaded region denotes $\pm1$ standard deviation. The line is a guide to the eye.}}
  \label{fitted_n_vs_concentration}
  \vspace{-0.4cm}
\end{figure}

As a baseline, we extracted $T_2$ from each Hahn-echo signal by fitting the envelope of its revivals. Revival peaks were identified using a peak-finding algorithm, keeping only peaks that are the maximum within a $\pm10$\,\textmu s window, which is shorter than the revival period for all fields used (15.6--23.4\,\textmu s for 40--60\,G), and lie close to its center. To suppress spurious peaks caused by noise, the minimum peak prominence and height were increased with the noise level (Table\,\ref{tab:fit_params}). Together with the point at $\tau=0$, the peak amplitudes were fitted to a stretched exponential, $S(\tau)=\exp[-(2\tau/T_2)^n]$, with $T_2\in[0,16]$\,ms and $n\in[0.5,4]$ (initial values $T_2=600$\,\textmu s, $n=2$). The fitted mean exponent $n$ ranges between $\sim$2.0 and 2.4 across concentrations, well below the commonly used value of $n=3$, and varies considerably between bath realizations, with standard deviations of up to $\sim$0.65 at low concentrations (Fig.\,\ref{fitted_n_vs_concentration}).

If the fit failed, $T_2$ was taken as the time at which the linearly interpolated envelope crosses $1/e$.

The extracted $T_2$ was converted into a concentration using a power-law calibration, $\log c = a\log T_2 + b$, obtained separately for each noise level by a linear fit to the mean $T_2$ of each concentration in the training set (main text). The resulting accuracies for the different noise levels are shown in Fig.\,\ref{accuracy_vs_noise}.

\begin{table}[h!]
\centering
\footnotesize
\begin{tabular}{ccc}
\hline
Noise $\sigma$ & Min. prominence & Min. height \\
\hline
0    & 0.2 & 0.05 \\
0.02 & 0.2 & 0.1 \\
0.04 & 0.2 & 0.2 \\
0.06 & 0.3 & 0.3 \\
0.08 & 0.4 & 0.4 \\
0.10 & 0.5 & 0.5 \\
\hline
\end{tabular}
\caption{\footnotesize{Peak-finding thresholds used for envelope fitting at each noise level.}}
\label{tab:fit_params}
\end{table}

\subsection{Maximum-likelihood classification based on \texorpdfstring{$T_2$}{T2}}
\label{sec:ml_t2}

The power-law calibration used in power-law fitting is not necessarily the optimal way to infer the concentration from $T_2$. As a stronger $T_2$-based baseline, we therefore classified the concentration directly from $T_2$ by maximum likelihood, using the same $T_2$ values extracted by the envelope fit. For each concentration $c$, the distribution of $\log T_2$ over the 700 training signals was described by a Gaussian with mean $\mu_c$ and standard deviation $s_c$. The logarithm is used because the bath-to-bath variation of $T_2$ is multiplicative, so that the distributions are approximately Gaussian in $\log T_2$ (Fig.\,\ref{t2_histogram_overlap}), consistent with the power-law dependence of $T_2$ on concentration. Each validation signal was then assigned to the concentration that maximizes the likelihood of its measured $T_2$
\begin{equation}
\hat{c} = \arg\max_{c}\; \frac{1}{\sqrt{2\pi}\,s_c}\exp\!\left[-\frac{(\log T_2-\mu_c)^2}{2s_c^2}\right]
\label{eq:ml_t2}
\end{equation}
Since all concentrations have the same number of training signals, this is also the most probable concentration given $T_2$, and it is the optimal decision rule based on $T_2$ alone, provided the distributions are well described by the model. In practice, Eq.\,\ref{eq:ml_t2} amounts to a set of $T_2$ thresholds located at the crossing points of neighboring distributions. Unlike power-law fitting, every signal is assigned to one of the investigated concentrations, so no predictions fall outside the accepted ranges. The result is insensitive to the details of the model such that describing the distributions by Gaussians in $T_2$ instead of $\log T_2$, or by kernel density estimates in either variable, changes the overall accuracy by at most 1.5 percentage points, comparable to the statistical uncertainty.

\begin{figure}[ht!]
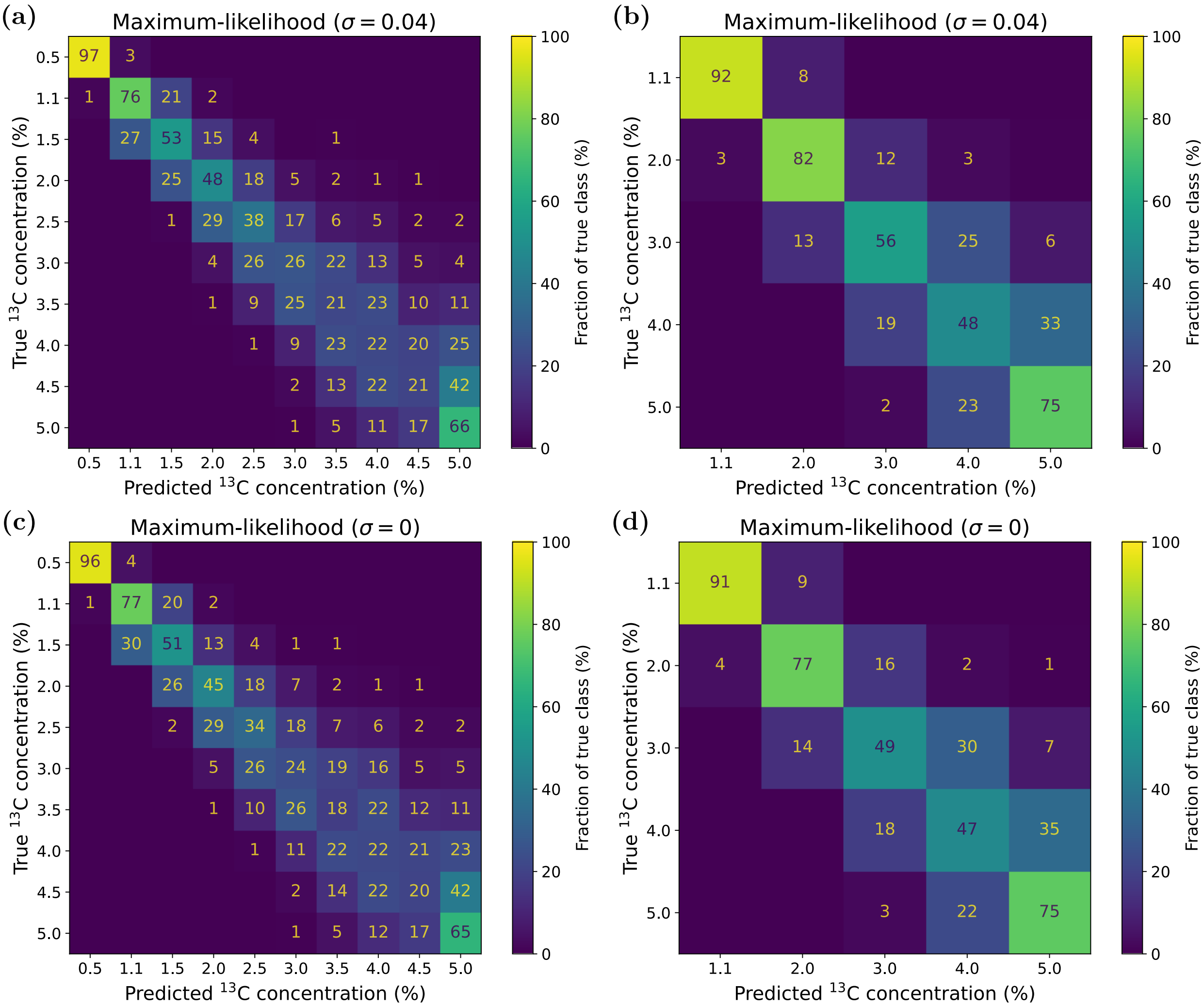

     \centering
    \begin{subfigure}[t]{0.495\textwidth}  
\phantomsubcaption{}\label{ml_t2_10c_sig04}
    \stackinset{l}{0pt}{t}{0pt} {\footnotesize\textbf{(a)}}
{\includesvg[width=1.0\linewidth]{Figures_SI/ml_t2_confusion_10c_sigmap04.svg}}
  \end{subfigure}\hfill
\hspace{-1 mm}
    \begin{subfigure}[t]{0.495\textwidth}  
\phantomsubcaption{}\label{ml_t2_5c_sig04}
    \stackinset{l}{0pt}{t}{0pt}{\footnotesize\textbf{(b)}}%
{\includesvg[width=1.0\linewidth]{Figures_SI/ml_t2_confusion_5c_sigmap04.svg}}
  \end{subfigure}
      \begin{subfigure}[t]{0.495\textwidth}  
\phantomsubcaption{}\label{ml_t2_10c_sig00}
    \stackinset{l}{0pt}{t}{0pt}{\footnotesize\textbf{(c)}}%
{\includesvg[width=1.0\linewidth]{Figures_SI/ml_t2_confusion_10c_sigmap00.svg}}
  \end{subfigure}
      \begin{subfigure}[t]{0.495\textwidth}  
\phantomsubcaption{}\label{ml_t2_5c_sig00}
    \stackinset{l}{0pt}{t}{0pt}{\footnotesize\textbf{(d)}}%
{\includesvg[width=1.0\linewidth]{Figures_SI/ml_t2_confusion_5c_sigmap00.svg}}
  \end{subfigure}

  \vspace{-0.3cm}
  
\caption{\footnotesize{\textbf{Maximum-likelihood classification from $T_2$.} Confusion matrices for (a) ten and (b) five concentrations with noisy signals ($\sigma=0.04$), and for (c) ten and (d) five concentrations with noise-free signals ($\sigma=0$). Each row shows the percentage of the 300 validation signals of a true concentration assigned to each concentration. In contrast to power-law fitting (Fig.\,\ref{accumulated_accuracy_with_noise} in the main text and Fig.\,\ref{confusion_matrices}), every signal is assigned to one of the investigated concentrations.}}
\label{fig:ml_t2}
  \vspace{-0.4cm}
\end{figure}

The maximum-likelihood classifier reaches 46.9\,\% and 70.4\,\% for ten and five concentrations at $\sigma=0.04$ (Fig.\,\ref{cumulative_accuracy_10c} and Fig.\,\ref{cumulative_accuracy_5c} in the main text), and 45.1\,\% and 68.1\,\% for noise-free signals (Fig.\,\ref{cumulative_accuracy_10c_sig00} and Fig.\,\ref{cumulative_accuracy_5c_sig00}), about 5 percentage points above power-law fitting, but still 9--17 percentage points below the NN. The slightly lower values for noise-free signals are within the statistical uncertainty (Sec.\,\ref{sec:noisy_signals}). The corresponding confusion matrices are shown in Fig.\,\ref{fig:ml_t2}. For concentrations between 0.5\,\% and 4.5\,\%, its per-concentration accuracies agree with those of power-law fitting within a few percentage points (comparing Fig.\,\ref{ml_t2_10c_sig04} with Fig.\,\ref{fitting_confusion_10c_sig04} in the main text). Its higher overall accuracy arises almost entirely from the 5.0\,\% class (66\,\% compared with 22\,\% for power-law fitting), which absorbs the signals that power-law fitting overestimates beyond the investigated range. The conversion from $T_2$ to concentration is therefore not the limiting factor. Any $T_2$-based method is limited by the overlap of the $T_2$ distributions (Fig.\,\ref{t2_histogram_overlap} in the main text). In contrast, the NN outperforms both $T_2$-based methods at all intermediate concentrations (1.1--4.5\,\%), and is surpassed only at 5.0\,\%, where its predictions are pulled toward 4.5\,\% at the edge of the training range. Note that the comparison favors the maximum-likelihood classifier as its decision boundaries are optimized directly for the discrete concentrations, whereas the NN is trained to predict a continuous concentration and its predictions are evaluated with fixed accepted ranges (Table\,\ref{tab:class_bounds}) that are not adapted to them. The NN nevertheless achieves substantially higher accuracy.

\section{Regression vs. classification}
\label{sec:classification}

\subsection{Classification network}

\begin{figure}[ht!]
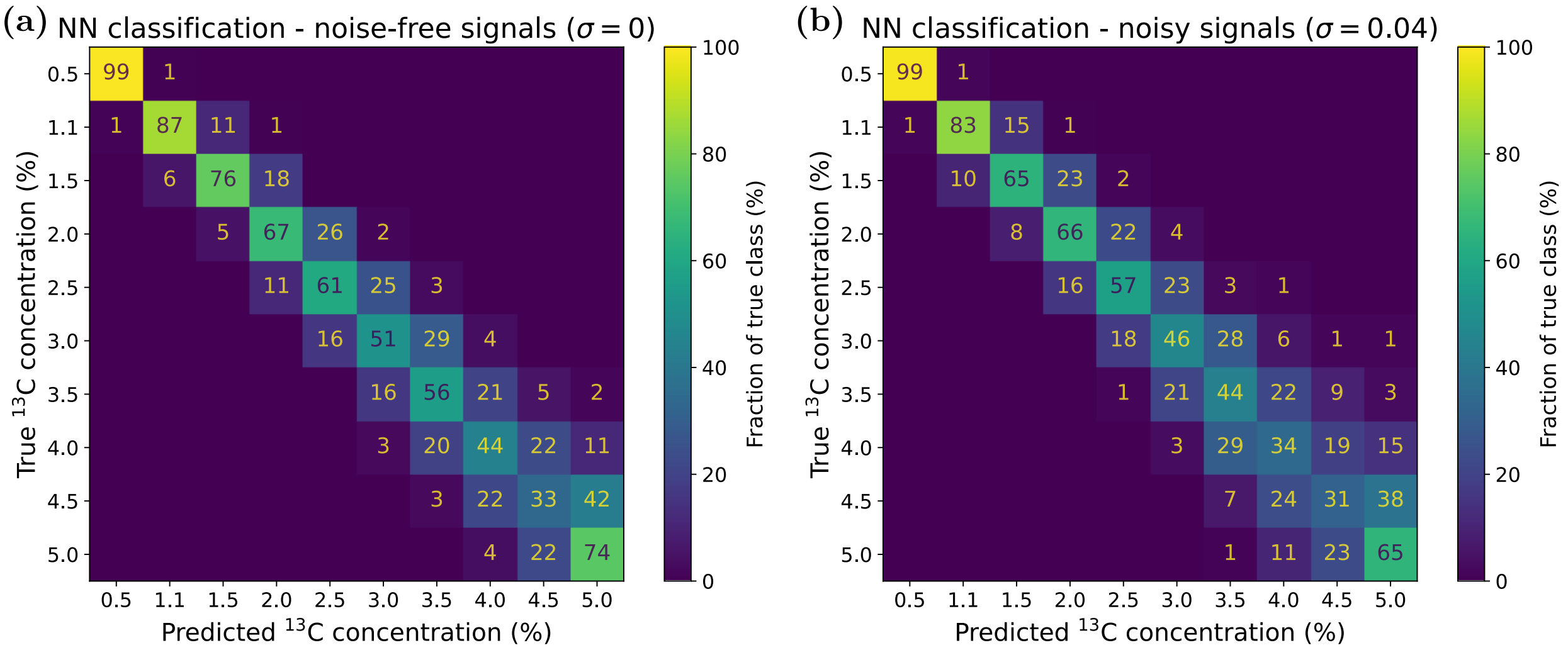

     \centering

    \begin{subfigure}[t]{0.495\textwidth}  
\phantomsubcaption{}\label{NN_classification_10c_sig00}
    \stackinset{l}{0pt}{t}{0pt} {\footnotesize\textbf{(a)}}
    {\includesvg[width=1.0\linewidth]{Figures_SI/NN_classification_10c_sigmap00.svg}}
  \end{subfigure}\hfill
\hspace{-1 mm}
    \begin{subfigure}[t]{0.495\textwidth}  
\phantomsubcaption{}\label{NN_classification_10c_sig04}
    \stackinset{l}{0pt}{t}{0pt}{\footnotesize\textbf{(b)}}%
    {\includesvg[width=1.0\linewidth]{Figures_SI/NN_classification_10c_sigmap04.svg}}
  \end{subfigure}

  \vspace{-0.3cm}
  \caption{\footnotesize{\textbf{Classification network.} Confusion matrices of a network with the same architecture as the regression network, trained as a classifier with a cross-entropy loss, for ten concentrations with (a) noise-free signals ($\sigma=0$) and (b) noisy signals ($\sigma=0.04$). Each row shows the percentage of the 300 validation signals of a true concentration assigned to each concentration.}}
\label{fig:classifier_cm}
  \vspace{-0.4cm}
\end{figure}

To test whether the choice of the loss function affects the results, we trained a network with the same architecture and hyperparameters as a classifier, with a softmax output over the ten concentrations and a cross-entropy loss. The classifier reached an overall accuracy of 64.9\,\% for noise-free signals and 59.0\,\% at $\sigma=0.04$, compared with 62.1\,\% and 57.2\,\% for the regression network. Its confusion matrices (Figs.\,\ref{NN_classification_10c_sig00} and \ref{NN_classification_10c_sig04}) show that the per-concentration accuracies of the two networks are similar except at the two highest concentrations. Like maximum-likelihood classification (Sec.\,\ref{sec:ml_t2}), the classifier assigns every signal to one of the investigated concentrations, so that its highest class has no upper bound. It therefore reaches 74\,\% at 5.0\,\%\,\isotope[13]{C} for noise-free signals and 65\,\% at $\sigma=0.04$, but assigns 42\,\% and 38\,\% of the 4.5\,\%\,\isotope[13]{C} signals, respectively, to 5.0\,\%\,\isotope[13]{C}. In contrast, the regression network pulls the predictions for 5.0\,\%\,\isotope[13]{C} toward 4.5\,\%\,\isotope[13]{C} (Fig.\,\ref{NN_confusion_10c_sig04} in the main text). The small difference in overall accuracy thus arises from the different treatment of the edge of the training range, and both networks extract comparable information from the signals.

A smaller version of the classifier, with $\sim$4$\times10^{4}$ instead of $\sim$3$\times10^{5}$ trainable parameters, showed less overfitting but a slightly lower accuracy (57\,\% compared with 59\,\% at $\sigma=0.04$), reflecting the usual trade-off between model capacity and overfitting and showing that the performance does not rely on over-parameterization.

We nevertheless use regression, since the \isotope[13]{C} concentration is a continuous quantity. A regression network provides a continuous estimate rather than one of a fixed set of values, and can thus also be applied to concentrations between the training values as described in the next subsection (Sec.\,\ref{sec:interpolation}).

\subsection{Interpolation to unseen concentrations}
\label{sec:interpolation}

\begin{figure}[ht!]
     \centering
        \includesvg[width=0.5\textwidth]{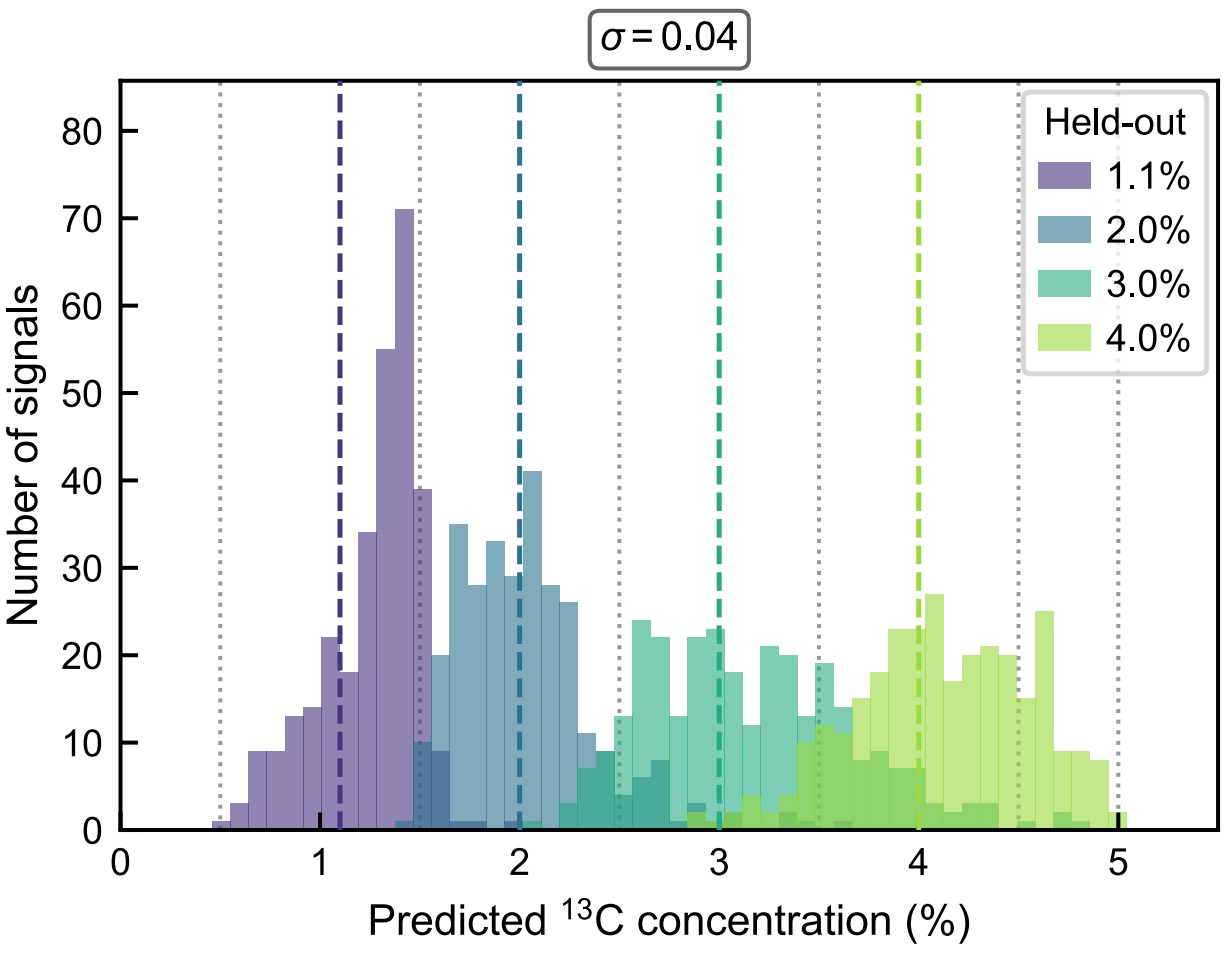}
         \vspace{-0.5cm}
     \hspace{0cm}
\caption{\footnotesize{\textbf{Interpolation to unseen concentrations.} Histograms of the predictions of a regression network trained only on 0.5, 1.5, 2.5, 3.5, 4.5, and 5.0\,\%\,\isotope[13]{C}, for the four held-out concentrations 1.1, 2.0, 3.0, and 4.0\,\%\,\isotope[13]{C} (300 validation signals each, $\sigma=0.04$). Dashed lines mark the true held-out concentrations, and dotted gray lines the training concentrations.}}
\label{fig:interpolation}
\end{figure}

To test whether the regression network learns a continuous relation between the signal and the concentration, we trained the same network, with the same hyperparameters and $\sigma=0.04$, on only six concentrations (0.5, 1.5, 2.5, 3.5, 4.5, and 5.0\,\%\,\isotope[13]{C}) and evaluated it on the validation signals of the four remaining concentrations (1.1, 2.0, 3.0, and 4.0\,\%\,\isotope[13]{C}), which were not used for training or model selection. The predictions for the held-out concentrations are centered close to their true values, with mean predictions of 1.27, 2.03, 3.16, and 4.12\,\%\,\isotope[13]{C}, rather than at the neighboring training concentrations (Fig.\,\ref{fig:interpolation}). Using the accepted ranges of Table\,\ref{tab:class_bounds}, the accuracies for 2.0, 3.0, and 4.0\,\%\,\isotope[13]{C} (58, 33, and 38\,\%) are within 4--7 percentage points of those obtained by the network trained on all ten concentrations (63, 40, and 42\,\%) and exceed those of power-law fitting calibrated on all ten concentrations (48, 25, and 22\,\%). The accuracy is lower for 1.1\,\%\,\isotope[13]{C} (30\,\%), which lies in the widest gap of the reduced training set, where the predictions are biased toward 1.5\,\%\,\isotope[13]{C}. The mean absolute error over all held-out signals is 0.33\,\%\,\isotope[13]{C}. These results show that the network interpolates between training concentrations, which neither the classification network nor maximum-likelihood classification can do by construction, since both can only assign one of the concentrations included in the training set.

\clearpage
\section{Noisy signals and noise dependence}\label{sec:noisy_signals}
To account for measurement noise, each simulated signal $S(\tau_i)$, sampled at time points $\tau_i$, was perturbed by additive zero-mean Gaussian noise
\begin{equation}
S_{\mathrm{noisy}}(\tau_i) = S(\tau_i) + x_i, \qquad
P(x_i) = \frac{1}{\sqrt{2\pi}\,\sigma}\exp\!\left(-\frac{x_i^2}{2\sigma^2}\right)
\label{eq:noise}
\end{equation}
where the $x_i$ are independent for each time point and each signal, and $\sigma$ ranges from 0 (noise-free) to 0.10.

In optically detected NV measurements, the dominant noise source is typically photon shot noise\,\cite{Degen2017}. The number of detected photons per time point follows a Poisson distribution, which, for the large photon numbers accumulated over many repetitions, is well approximated by a Gaussian distribution with standard deviation $\sqrt{N_{\mathrm{ph}}}$, where $N_{\mathrm{ph}}$ is the total number of detected photons. For a normalized signal, the resulting noise is approximately $\sigma\approx1/(\epsilon\sqrt{N_{\mathrm{ph}}})$, where $\epsilon$ is the relative optical contrast between the spin states. For a typical contrast of $\epsilon\approx0.3$, a noise level of $\sigma=0.04$ thus corresponds to $N_{\mathrm{ph}}\sim7\times10^3$ detected photons per time point. With a count rate of $\sim$100\,kcps and a readout window of 300\,ns, this corresponds to $\sim$0.03 detected photons per readout and thus $\sim2\times10^5$ repetitions per time point, which is typical for averaged Hahn-echo measurements. 

\begin{figure}[ht!]
     \centering
        \includesvg[width=1.0\textwidth]{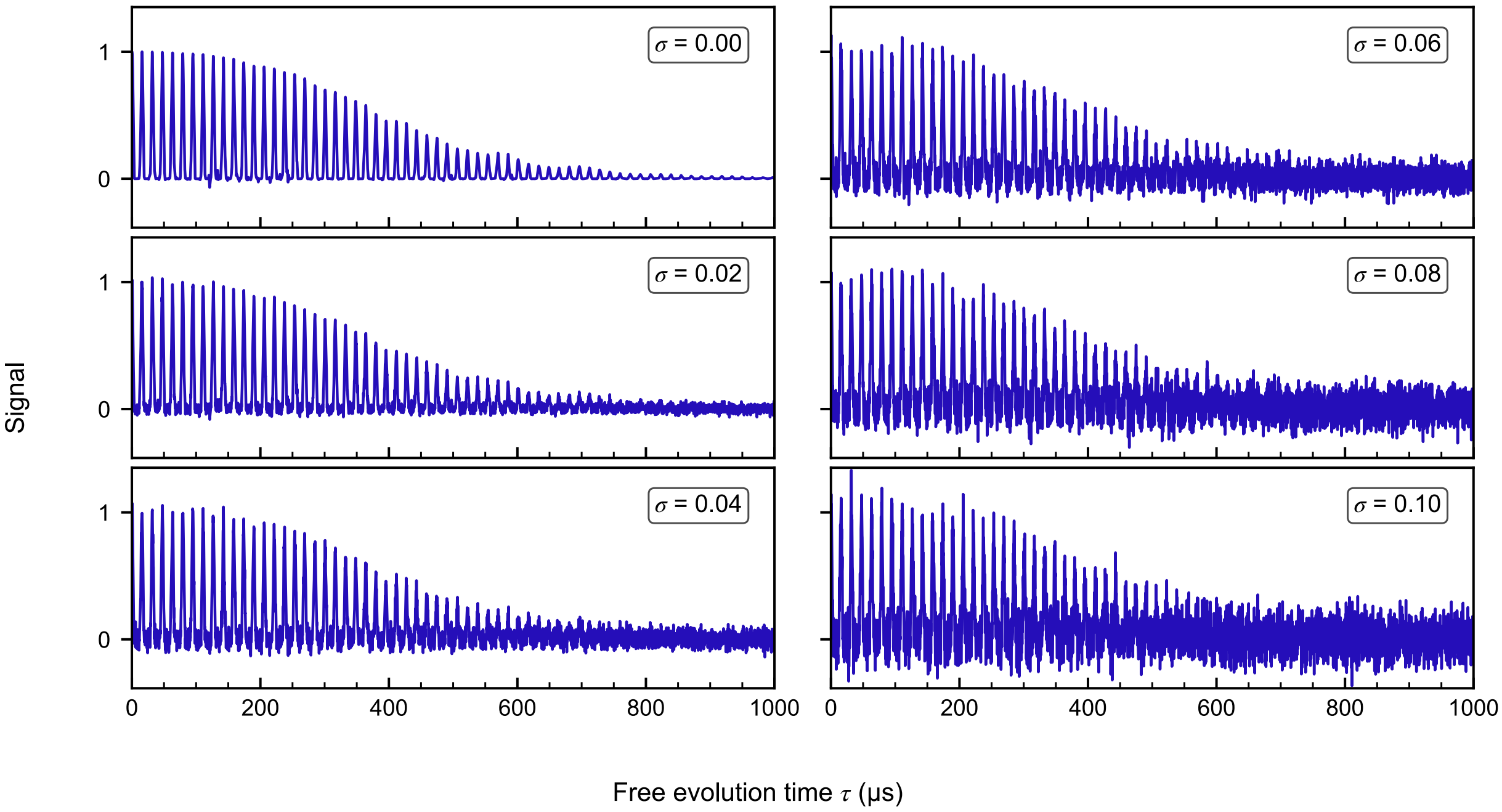}
         \vspace{-0.5cm}
     \hspace{0cm}
\caption{\footnotesize{\textbf{Noisy signals}. Simulated Hahn-echo 
signal for a single \isotope[13]{C} configuration at 1.1\%, with 
Gaussian noise of standard deviation $\sigma$ added independently 
at each time point. $\sigma$ is given relative to the normalized 
signal (maximum of 1) and ranges from 0 (noise-free) to 0.10. 
The revivals remain visible at short times for all noise levels, although they become increasingly obscured by noise at longer times.
}}
\label{noisy_signals_figure}
\end{figure}

Figure\,\ref{noisy_signals_figure} shows a simulated signal for a single \isotope[13]{C} configuration at 1.1\,\% with the different noise levels. The revivals remain clearly visible at all noise levels at short times, whereas at longer times, where the revival amplitude decreases, they become increasingly obscured by noise, and for $\sigma\geq0.08$ the late-time revivals and their fine modulations are barely distinguishable from the noise.

\begin{figure}[ht!]
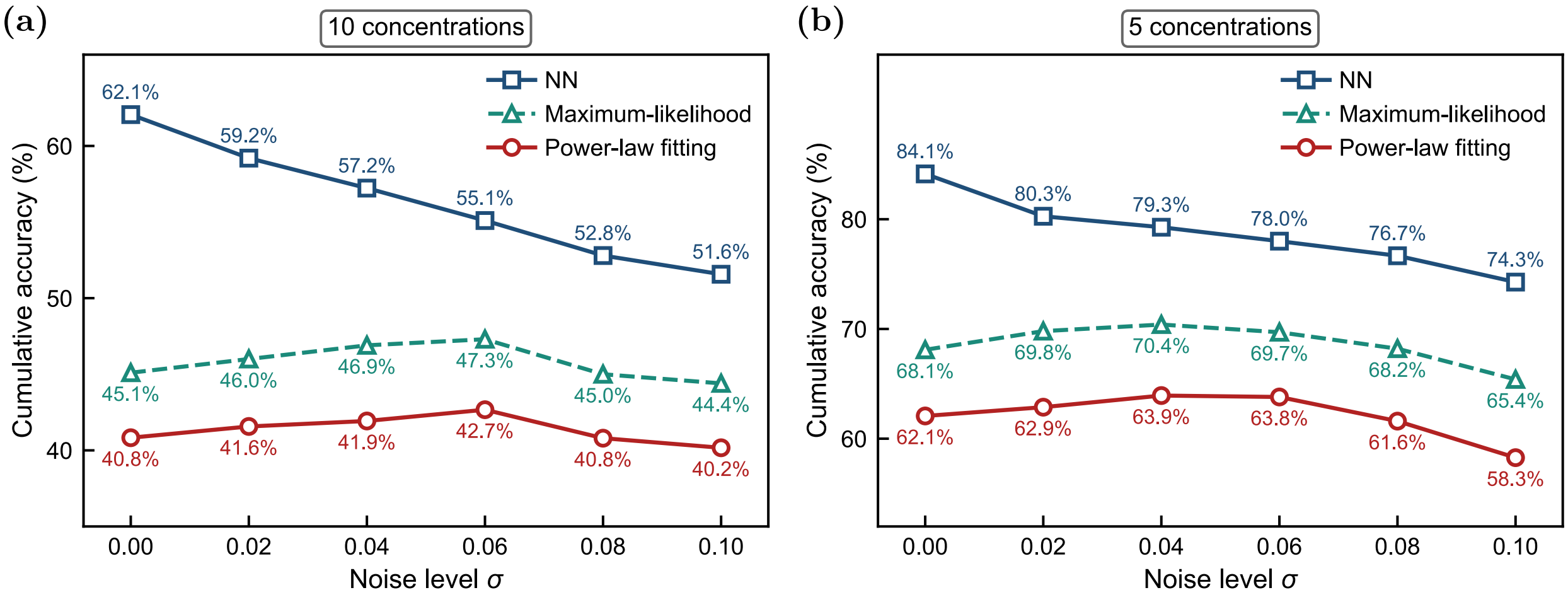

     \centering
    \begin{subfigure}[t]{0.495\textwidth}  
\phantomsubcaption{}\label{sigma_vs_accuracy_10c}
    \stackinset{l}{0pt}{t}{0pt} {\footnotesize\textbf{(a)}}
    {\includesvg[width=1.0\linewidth]{Figures_SI/sigma_vs_accuracy_10c_new.svg}}
  \end{subfigure}\hfill
\hspace{-1 mm}
    \begin{subfigure}[t]{0.495\textwidth}  
\phantomsubcaption{}\label{sigma_vs_accuracy_5c}
    \stackinset{l}{0pt}{t}{0pt}{\footnotesize\textbf{(b)}}%
    {\includesvg[width=1.0\linewidth]{Figures_SI/sigma_vs_accuracy_5c_new.svg}}
  \end{subfigure}

  \vspace{-0.3cm}
  \caption{\footnotesize{\textbf{Accuracy versus noise level.} Cumulative accuracy over the full concentration range as a function of the noise level $\sigma$, for the NN (blue squares), maximum-likelihood classification from $T_2$ (dashed green triangles, Sec.\,\ref{sec:ml_t2}), and power-law fitting (red circles). Lines are guides to the eye. (a) Ten concentrations (0.5--5.0\%). (b) Five concentrations (1.1--5.0\%).}}
  \label{accuracy_vs_noise}
  \vspace{-0.4cm}
\end{figure}

The accuracy of the NN, power-law fitting, and maximum-likelihood classification as a function of the noise level is shown in Fig.\,\ref{accuracy_vs_noise}. For each noise level, a separate NN was trained, and the fitting procedure was adapted with noise-dependent peak-finding thresholds (Table\,\ref{tab:fit_params}). For ten concentrations (Fig.\,\ref{sigma_vs_accuracy_10c}), the NN accuracy decreases monotonically from 62.1\,\% at $\sigma=0$ to 51.6\,\% at $\sigma=0.10$, whereas the accuracy of power-law fitting remains nearly constant between 40.2\,\% and 42.7\,\%. For five concentrations (Fig.\,\ref{sigma_vs_accuracy_5c}), the NN accuracy decreases from 84.1\,\% to 74.3\,\%, while power-law fitting remains between 61.6\,\% and 63.9\,\% up to $\sigma=0.08$ and drops to 58.3\,\% at $\sigma=0.10$. Maximum-likelihood classification, which uses the same extracted $T_2$ values, follows the same trend as power-law fitting, shifted upward by about 4--7 percentage points. It remains between 44.4\,\% and 47.3\,\% for ten concentrations, and between 68.1\,\% and 70.4\,\% for five concentrations up to $\sigma=0.08$, dropping to 65.4\,\% at $\sigma=0.10$. Consequently, the advantage of the NN decreases with increasing noise, from 21.3 to 11.4 percentage points over power-law fitting and from 17.0 to 7.2 percentage points over maximum-likelihood classification for ten concentrations, and from 22.0 to 16.0 and from 16.0 to 8.9 percentage points, respectively, for five concentrations, but remains substantial at all noise levels studied. This behavior is consistent with the NN exploiting the fine modulation features of the signals and the detailed shape of the decay, such as its stretched-exponential form, which are progressively masked by noise, whereas both $T_2$-based methods reduce each signal to a single decay time extracted from the revival peaks, which is less affected. The small variations in the accuracy of the $T_2$-based methods up to $\sigma=0.08$ are comparable to the statistical uncertainty of about 1--1.5 percentage points (for 1,500--3,000 validation signals). The drop at $\sigma=0.10$ for five concentrations, seen for both $T_2$-based methods, probably happens because noise starts to hide the weaker late-time revivals, even with the higher peak-finding thresholds.

\clearpage
\section{Disjoint cluster algorithm convergence}\label{sec:disjoint_convergence}

To verify the convergence of the disjoint-cluster approximation, we followed the procedure of Maze et al.\,\cite{Maze2008PRB}. For a given bath realization, the Hahn-echo signal $S_g$ was computed for maximum group sizes $g=1$--7 using the same \isotope[13]{C} coordinates and the same simulation parameters as for the datasets in the main text ($B=50$\,G along the NV axis, a sphere of radius 5\,nm, and $\tau$ from 0 to 1\,ms). Here, $g=6$ is the group size used for the datasets, and $g=7$ serves as a convergence check. The analysis was performed for 20 bath realizations at  1.1\,\% (natural abundance) and 5\,\% \isotope[13]{C}.

\begin{figure}[ht!]
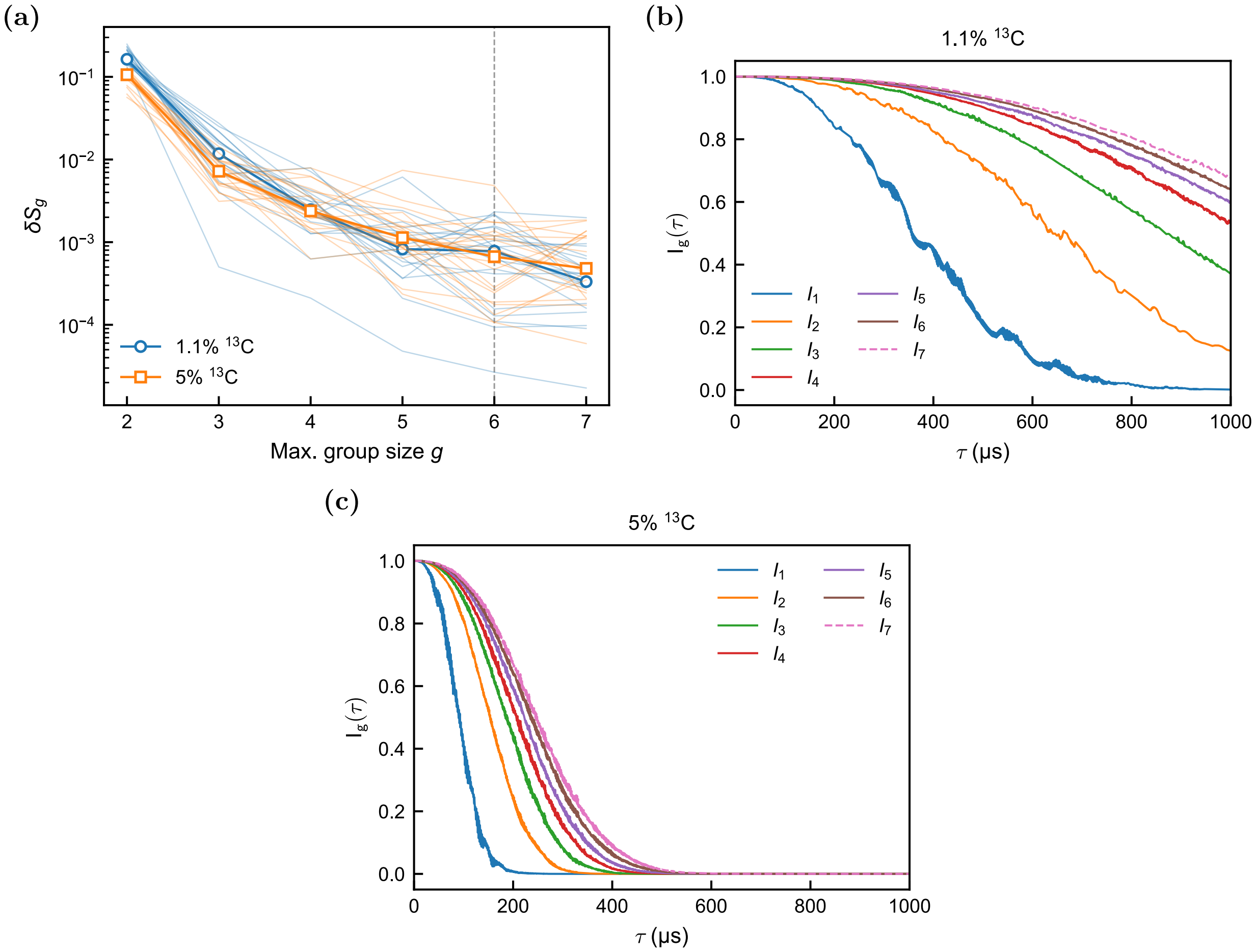

     \centering

    \begin{subfigure}[t]{0.495\textwidth}  
\phantomsubcaption{}\label{convergence_dSg}
    \stackinset{l}{0pt}{t}{0pt} {\footnotesize\textbf{(a)}}
    {\includesvg[width=1.0\linewidth]{Figures_SI/dSg.svg}}
  \end{subfigure}\hfill
\hspace{-1 mm}
    \begin{subfigure}[t]{0.495\textwidth}  
\phantomsubcaption{}\label{convergence_Ig_1p1}
    \stackinset{l}{0pt}{t}{0pt}{\footnotesize\textbf{(b)}}%
    {\includesvg[width=1.0\linewidth]{Figures_SI/Ig_1p1pct.svg}}
  \end{subfigure}
\hspace{-1 mm}
    \begin{subfigure}[t]{0.495\textwidth}  
\phantomsubcaption{}\label{convergence_Ig_5p0}
    \stackinset{l}{0pt}{t}{0pt}{\footnotesize\textbf{(c)}}%
    {\includesvg[width=1.0\linewidth]{Figures_SI/Ig_5pct.svg}}
  \end{subfigure}
  
  \vspace{-0.3cm}
  \caption{\footnotesize{\textbf{Convergence of the disjoint-cluster approximation.} All simulations at $B=50$\,G along the NV axis.
(a) Difference between signals computed with consecutive maximum group sizes, $\delta S_g$ (Eq.\,(10) of Ref.\,\cite{Maze2008PRB}), for 1.1\,\% (blue circles) and 5\,\% (orange squares) \isotope[13]{C}. Thin lines show 20 individual bath realizations for each concentration, and thick lines with markers show their median. The dashed line marks $g=6$, used for the datasets in this work.
(b), (c) Indicator $I_g(\tau)$ of the interactions neglected between groups (Eq.\,(11) of Ref.\,\cite{Maze2008PRB}), given by the product of the pair pseudospins of all neglected pairs, for $g=1$--7 and a single bath realization at (b) 1.1\,\% and (c) 5\,\% \isotope[13]{C}. $I_g$ approaches unity with increasing $g$, and $I_6$ and $I_7$ nearly coincide. $I_g$ deviates significantly from unity only at times when the echo signal has already largely decayed, so the neglected interactions have a negligible effect on the signal.
}}
  \label{disjoint_convergence}
  \vspace{-0.4cm}
\end{figure}

As a first measure of convergence, we used the difference between signals computed with consecutive maximum group sizes\,\cite{Maze2008PRB}
\begin{equation*}
\delta S_g=\left[\frac{1}{T}\int_0^{T}\left(S_g(\tau)-S_{g-1}(\tau)\right)^2 d\tau\right]^{1/2}
\end{equation*}
where the integration window $T$ was set to 1.25 times the $1/e$ decay time of $S_6$, so that the comparison is made over the relevant part of the signal for each realization. As shown in Fig.\,\ref{convergence_dSg}, the median $\delta S_g$ decreases by about two orders of magnitude, from $\sim10^{-1}$ at $g=2$ to $\sim10^{-3}$ at $g=6$, for both concentrations. While $\delta S_g$ varies by about an order of magnitude between individual realizations, the overall trend is the same for all of them.

\begin{figure}[ht!]
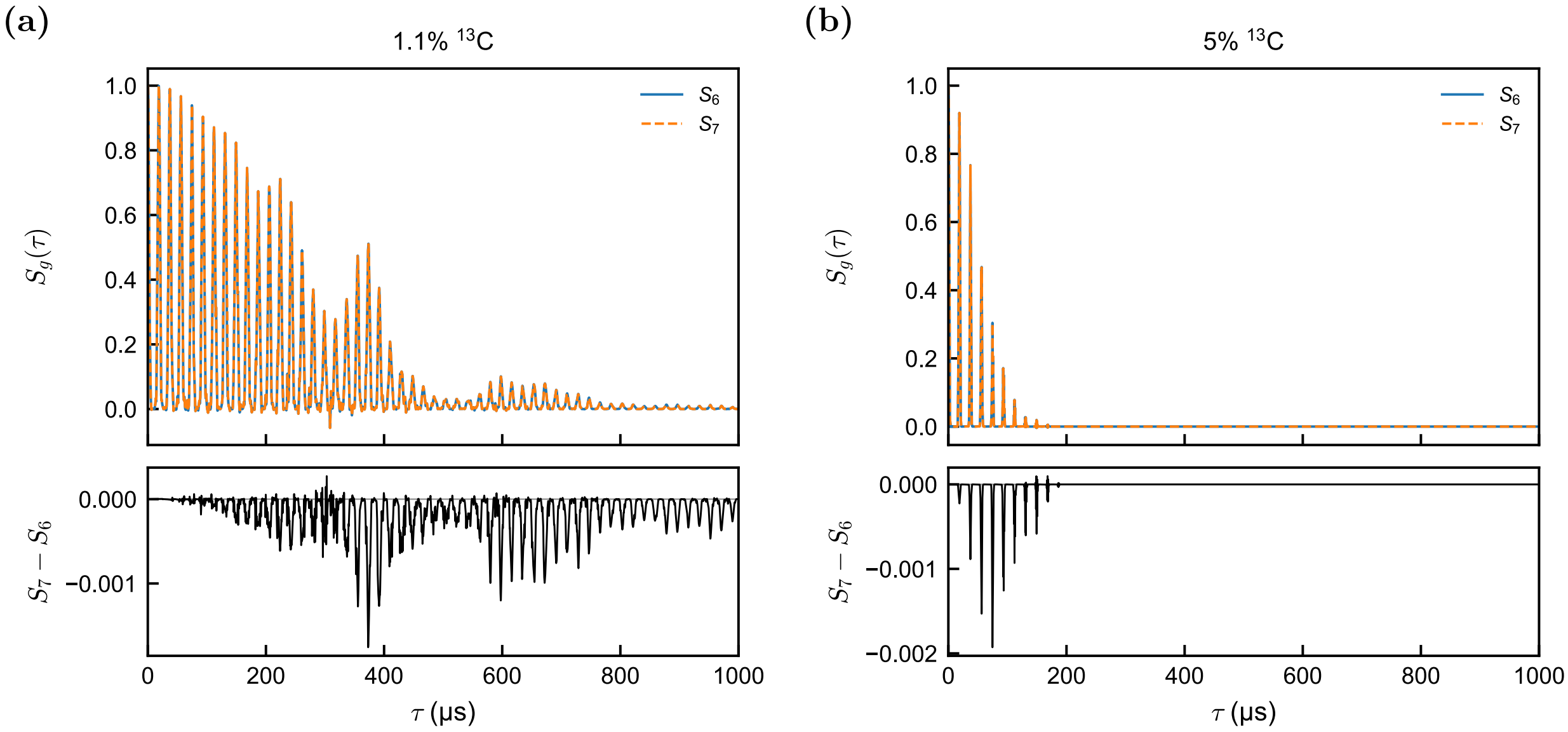

     \centering

    \begin{subfigure}[t]{0.495\textwidth}  
\phantomsubcaption{}\label{S_6_7_diff_1p1pc}
    \stackinset{l}{0pt}{t}{0pt} {\footnotesize\textbf{(a)}}
    {\includesvg[width=1.0\linewidth]{Figures_SI/S6_S7_diff_1p1_pct.svg}}
  \end{subfigure}\hfill
\hspace{-1 mm}
    \begin{subfigure}[t]{0.495\textwidth}  
\phantomsubcaption{}\label{S_6_7_diff_5pc}
    \stackinset{l}{0pt}{t}{0pt}{\footnotesize\textbf{(b)}}%
    {\includesvg[width=1.0\linewidth]{Figures_SI/S6_S7_diff_5p0_pct.svg}}
  \end{subfigure}

  \vspace{-0.3cm}
  \caption{\footnotesize{\textbf{Signals of consecutive group sizes.} All simulations at $B=50$\,G along the NV axis.
Top: Hahn-echo signals computed with maximum group sizes $g=6$ (solid) and $g=7$ (dashed) for a single bath realization at (a) 1.1\,\% and (b) 5\,\% \isotope[13]{C}. Bottom: the difference $S_7-S_6$. For both concentrations, the difference remains below $\sim2\times10^{-3}$ throughout the decay, more than an order of magnitude below the noise level $\sigma=0.04$ used in the main text, and vanishes once the signal has decayed. Comparison with Fig.\,\ref{disjoint_convergence} shows that the echo decays before the neglected intergroup interactions ($I_g$) become significant.
}}
\label{S6_S7_figure}
  \vspace{-0.4cm}
\end{figure}

As a second measure, we quantified the effect of the interactions neglected between different groups by the indicator\,\cite{Maze2008PRB}
\begin{equation*}
I_g(\tau)=\prod_{(n,m)\notin\,\mathrm{groups}}S_{nm}(\tau)
\end{equation*}
where the product runs over all pairs of nuclei $n$ and $m$ that belong to different groups, and $S_{nm}$ is the exact pseudospin of an isolated interacting pair (Eq.\,(8) of Ref.\,\cite{Maze2008PRB}). $I_g$ is bounded between 0 and 1, and values close to unity indicate that the neglected interactions have a negligible effect on the signal. As shown in Figs.\,\ref{convergence_Ig_1p1} and \ref{convergence_Ig_5p0}, $I_g$ approaches unity with increasing $g$, and $I_6$ and $I_7$ nearly coincide. At the $1/e$ decay time of the echo, $I_6\approx0.95$ for both concentrations, so the convergence is comparable. $I_g$ deviates significantly from unity only at later times, when the echo signal has already largely decayed (as can be seen in Fig.\,\ref{S6_S7_figure}).

The convergence is also directly visible in the signals themselves. Figure\,\ref{S6_S7_figure} compares $S_6$ and $S_7$ for the same bath realizations as in Figs.\,\ref{convergence_Ig_1p1} and \ref{convergence_Ig_5p0}. For both concentrations, the two signals are nearly indistinguishable, with $|S_7-S_6|\lesssim2\times10^{-3}$ throughout the decay. This difference is more than an order of magnitude below the noise level of $\sigma=0.04$ used in the main text, and therefore should not affect the NN or fitting results. Since the convergence at 5\,\% \isotope[13]{C} is comparable to that at natural abundance, $g=6$ is sufficient across the full concentration range considered.

\clearpage
\section{Comparison with the cluster-correlation expansion}\label{sec:cce_vs_disjoint}

To further validate our simulations, we compared the disjoint-cluster approach with the conventional cluster-correlation expansion (CCE), a widely used method for simulating the decoherence of a central spin in a nuclear spin bath, as implemented in the PyCCE package\,\cite{Onizhuk2021}. Both methods were applied to identical \isotope[13]{C} configurations. For CCE, we used third order (CCE-3) with a pair cutoff of $r_{\mathrm{dip}}=4$\,\AA, meaning that only pairs of nuclei closer than this distance are included in the cluster expansion.

The choice of $r_{\mathrm{dip}}$ involves a trade-off. In conventional CCE, the irreducible cluster contributions are obtained by dividing by the coherences of their subclusters. For \isotope[13]C nuclei strongly coupled to the NV center, these subcluster coherences can approach zero at certain times, leading to spurious spikes in the simulated signals. Increasing the pair cutoff $r_{\mathrm{dip}}$ includes more clusters containing such nuclei and therefore makes these divergences more frequent, so we restricted the cutoff to 4\,\AA. This value is comparable to the mean nearest-neighbor distance between \isotope[13]{C} nuclei at natural abundance 1.1\,\% ($\sim$4.5\,\AA), but larger than that at 5\,\% ($\sim$2.7\,\AA). CCE-3 with $r_{\mathrm{dip}}=4$\,\AA\ is therefore expected to describe the bath well at higher concentrations, but to miss part of the relevant nuclear pairs at low concentrations. The disjoint-cluster approach, in contrast, is free of such divergences, since the signal is a product of group signals without divisions, making it robust for configurations with \isotope[13]C nuclei strongly coupled to the NV.

\begin{figure}[ht!]
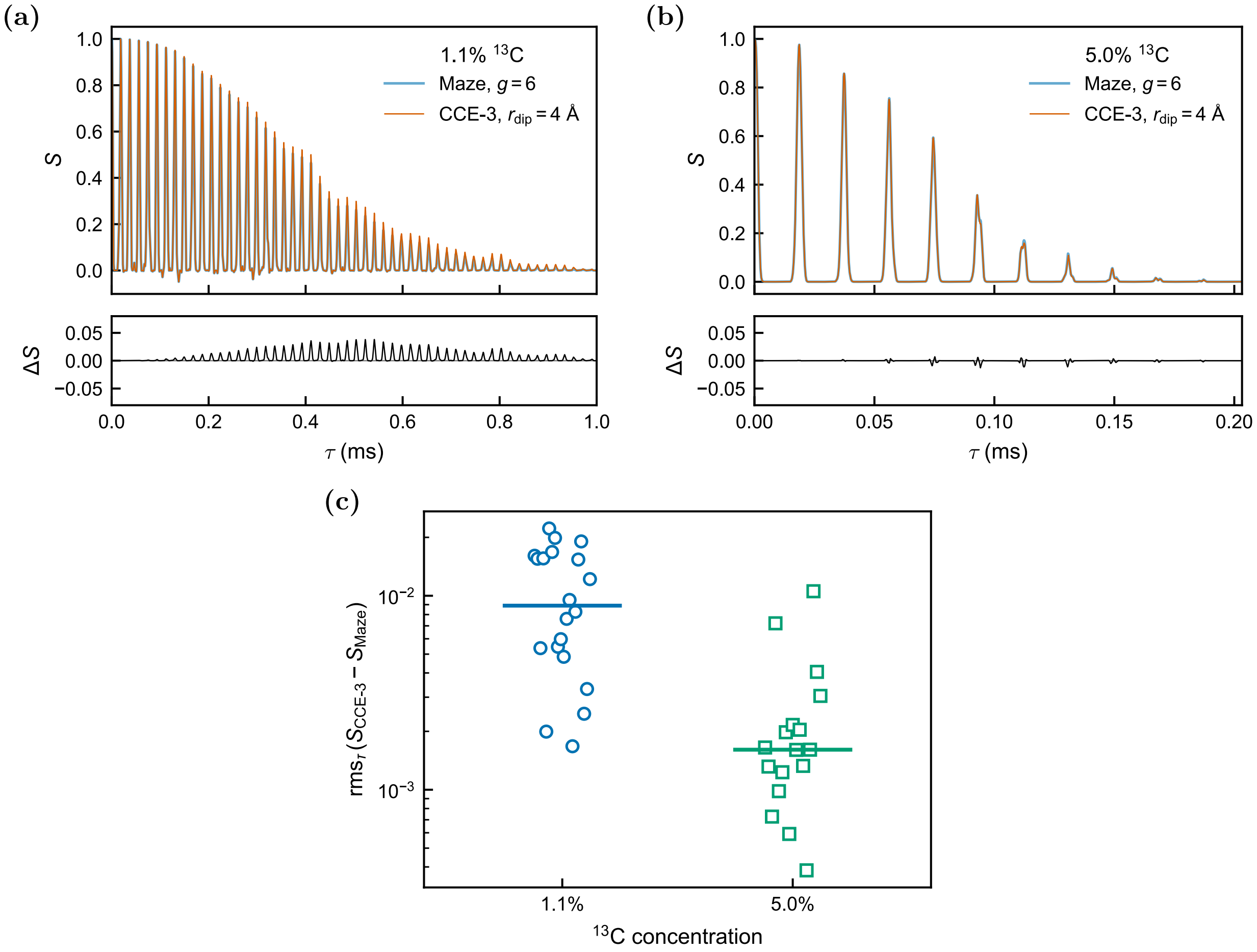

     \centering

    \begin{subfigure}[t]{0.495\textwidth}  
\phantomsubcaption{}\label{cce_vs_disjoint_1p1}
    \stackinset{l}{0pt}{t}{0pt} {\footnotesize\textbf{(a)}}
    {\includesvg[width=1.0\linewidth]{Figures_SI/maze_vs_cce3_c1p1.svg}}
  \end{subfigure}\hfill
\hspace{-1 mm}
    \begin{subfigure}[t]{0.495\textwidth}  
\phantomsubcaption{}\label{cce_vs_disjoint_5p0}
    \stackinset{l}{0pt}{t}{0pt}{\footnotesize\textbf{(b)}}%
    {\includesvg[width=1.0\linewidth]{Figures_SI/maze_vs_cce3_c5.svg}}
  \end{subfigure}
\hspace{-1 mm}
    \begin{subfigure}[t]{0.495\textwidth}  
\phantomsubcaption{}\label{maze_vs_cce3}
    \stackinset{l}{0pt}{t}{0pt}{\footnotesize\textbf{(c)}}%
    {\includesvg[width=1.0\linewidth]{Figures_SI/maze_vs_cce3.svg}}
  \end{subfigure}
  
  \vspace{-0.3cm}
  \caption{\footnotesize{\textbf{Comparison with the cluster-correlation expansion (CCE).} Hahn-echo signals computed with the disjoint-cluster approach ($g=6$) and with conventional CCE up to third order (CCE-3) with a pair cutoff of $r_{\mathrm{dip}}=4$\,\AA, using PyCCE\,\cite{Onizhuk2021}, for identical \isotope[13]{C} configurations at $B=50$\,G along the NV axis.
(a), (b) Signals for a single bath realization at (a) 1.1\,\% and (b) 5\,\% \isotope[13]{C} (top) and their difference $\Delta S=S_{\mathrm{CCE\text{-}3}}-S_{\mathrm{Maze}}$ (bottom).
(c) Root-mean-square difference over $\tau$ between the two methods for 20 bath realizations at each concentration. Horizontal lines indicate the median.
}}
  \label{maze_vs_cce}
  \vspace{-0.4cm}
\end{figure}


As shown in Figs.\,\ref{cce_vs_disjoint_1p1} and \ref{cce_vs_disjoint_5p0}, the two methods agree closely for both concentrations. At 1.1\,\%, small deviations ($|\Delta S|\lesssim0.04$) appear in the revival envelope at intermediate times, whereas at 5\,\% the signals are nearly identical throughout the decay. This is quantified in Fig.\,\ref{maze_vs_cce3} for 20 realizations per concentration. The median root-mean-square difference is $\sim9\times10^{-3}$ at 1.1\,\% and $\sim2\times10^{-3}$ at 5\,\%, in all cases below the noise level of $\sigma=0.04$ used in the main text. The better agreement at 5\,\% is consistent with the cutoff covering most of the relevant pairs at this concentration, whereas at natural abundance the missing pairs, together with the longer coherence time, lead to larger accumulated deviations.

\begin{figure}[ht!]
     \centering
        \includesvg[width=0.7\textwidth]{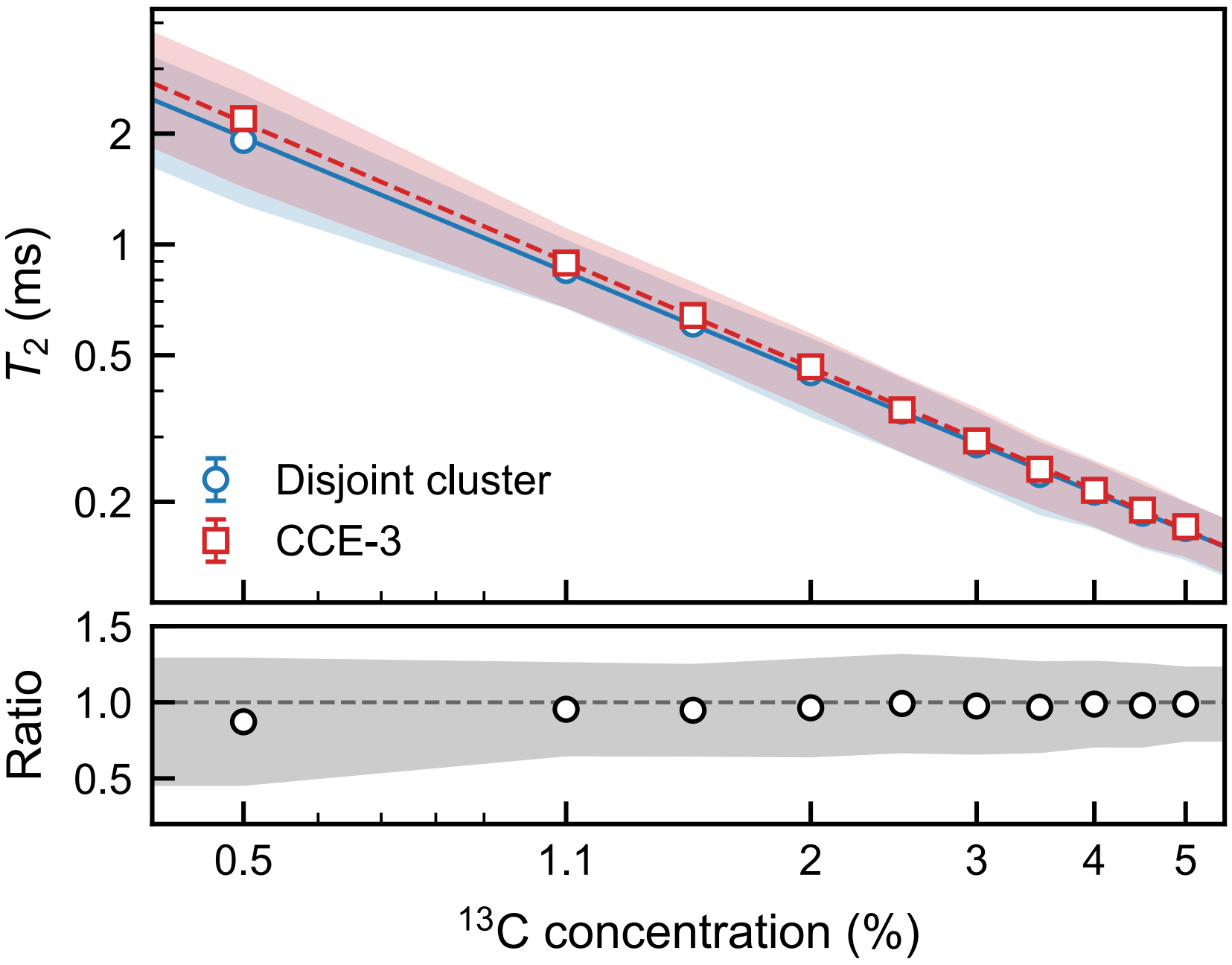}
     \hspace{0cm}
\caption{\footnotesize \textbf{Coherence time from envelope fitting of disjoint-cluster and CCE-3 signals.} Top: mean $T_2$ versus \isotope[13]{C} concentration, extracted by envelope fitting (Sec.\,\ref{sec:envelope_fitting}) of signals simulated with the disjoint-cluster method\,\cite{Maze2008PRB} used in this work (blue circles) and with CCE-3 ($r_{\mathrm{dip}}=4$\,\AA) using PyCCE\,\cite{Onizhuk2021} (red squares), with power-law fits $T_2=A\,c^{-\alpha}$. Bottom: ratio of the two, $T_2^{\mathrm{disjoint}}/T_2^{\mathrm{CCE\text{-}3}}$. Means are over $N=394$ bath configurations per concentration, and standard errors are smaller than the symbols. Shaded regions show $\pm1$ standard deviation, extrapolated beyond 0.5--5\,\% assuming constant relative spread.}
\label{disjoint_vs_cce}
\end{figure}


The agreement also holds for the coherence times extracted by envelope fitting over the full concentration range (Fig.\,\ref{disjoint_vs_cce}). Applying the same fitting procedure to signals from both methods, the mean $T_2$ agrees within the realization-to-realization spread for each concentration, and both follow the same approximate power-law dependence on the concentration. Above $\sim$2.5\,\% the two methods yield nearly identical mean $T_2$, whereas at lower concentrations the CCE-3 signals yield slightly longer coherence times (by $\sim$5\,\% at 1.1\,\% and $\sim$13\,\% at 0.5\,\%). This trend is consistent with the limited pair cutoff, which omits some of the nuclear interactions that drive decoherence at low concentrations and thus slightly underestimates the decay rate. Since the two methods yield statistically consistent $T_2$ distributions, the conclusions drawn from the envelope fitting analysis in the main text do not depend on the choice of simulation method.

Finally, to verify that the NN does not rely on features specific to the simulation method, we applied the NN trained on noise-free disjoint-cluster signals (Sec.\,\ref{sec:simulated_signals}) directly to noise-free CCE-3 signals for the ten concentrations, without any retraining. For each concentration, 500 CCE-3 signals were simulated, and signals affected by the numerical spikes discussed above were removed. Since up to 106 signals were removed for a single concentration (at 5\,\%), 394 signals were retained for each concentration to keep the test set balanced. On this test set, the NN achieved an overall accuracy of 58.7\,\%, compared with 62.1\,\% on the disjoint-cluster validation set, and the cumulative accuracy follows nearly the same dependence on the concentration range, decreasing from 98\,\% for 0.5\,\% \isotope[13]C to 78\,\% up to 2.0\,\%. The small reduction in accuracy is consistent with the residual differences between the two methods, in particular at low concentrations (Fig.\,\ref{maze_vs_cce} and Fig.\,\ref{disjoint_vs_cce}). These results show that the NN learns features that reflect the underlying spin bath physics rather than details of the simulation method.

\clearpage
\section{Ramsey signals}\label{sec:ramsey_signals}
In addition to the Hahn-echo signals, we simulated Ramsey (free-induction decay) signals for the same \isotope[13]C configurations. In a Ramsey sequence, $\pi/2$--$\tau$--$\pi/2$, there is no refocusing $\pi$ pulse, so the signal is sensitive to the quasi-static magnetic field produced by the nuclear spin bath and decays on the dephasing time scale $T_2^*$.

Following the derivation of the Hahn-echo signal in Sec.\,\ref{sec:signal_derivation}, the Ramsey signal is obtained by replacing the echo propagator with a single free evolution of duration $\tau$
\begin{equation*}
p_{\left|+\right\rangle }=\frac{1}{2}+\frac{1}{2^{N_c+1}}\mathrm{Re}\,\mathrm{Tr}\left[U_{-1}^{\dagger}(\tau)\,U_{0}(\tau)\right]
\end{equation*}
where $U_{0}$ and $U_{-1}$ are the bath propagators for the NV in $m_s=0$ and $m_s=-1$, respectively, and we assume resonant driving. Within the disjoint-cluster approximation, the trace factorizes into a product over clusters
\begin{equation*}
p_{\left|+\right\rangle }=\frac{1}{2}+\frac{1}{2^{N_c+1}}\mathrm{Re}\prod_{i=1}^{N_{\mathrm{clus}}}\mathrm{Tr}_i\left[U_{-1}^{\dagger}U_{0}\right]
\end{equation*}
In contrast to the Hahn echo, static hyperfine shifts are not refocused, so each \isotope[13]C contributes a phase that depends on its hyperfine coupling, and the signal is dominated by the distribution of static fields rather than by bath dynamics.

\begin{figure}[ht!]
     \centering
        \includesvg[width=1.0\textwidth]{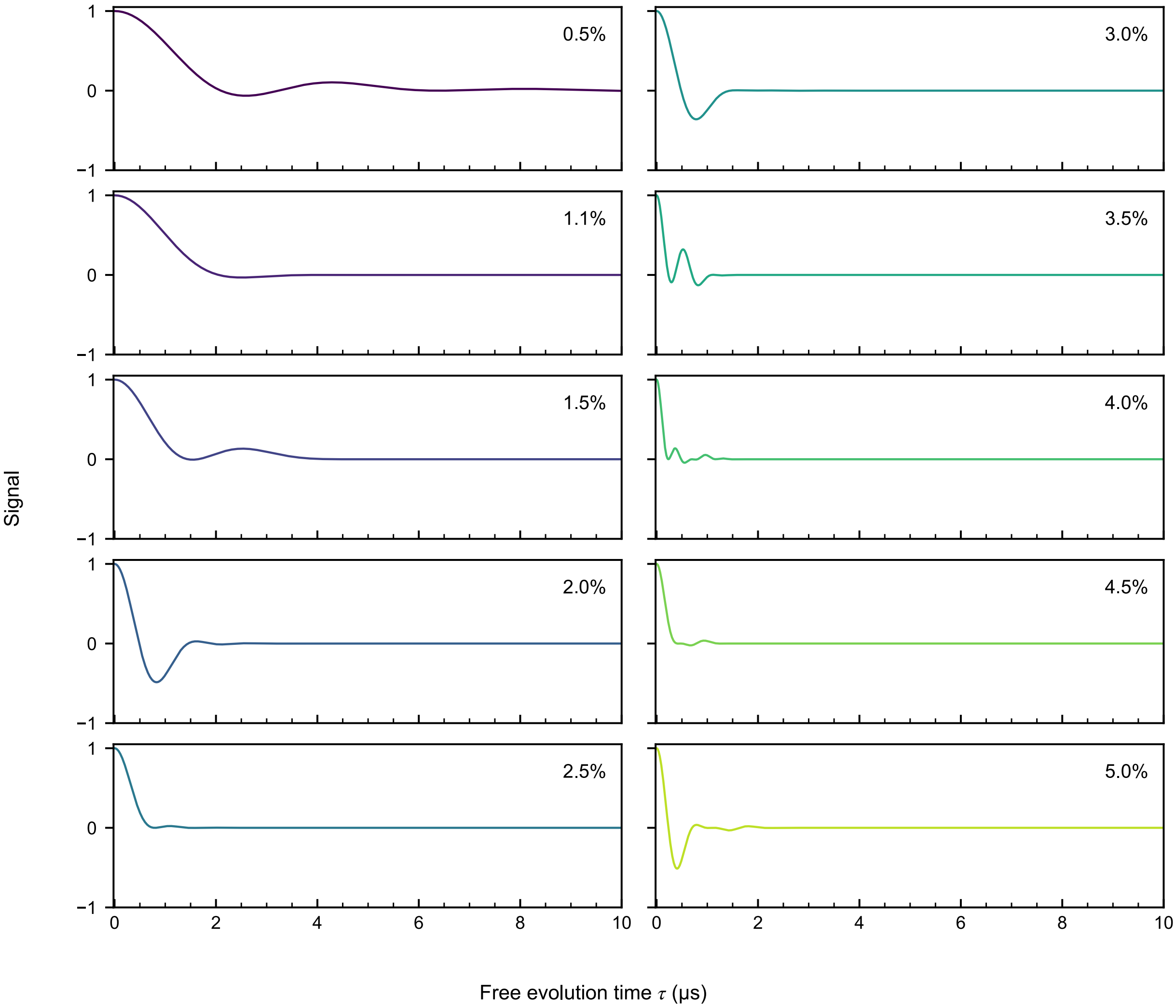}
     \vspace{-0.3cm}
\caption{\footnotesize \textbf{Simulated Ramsey signals.} Noise-free simulated Ramsey signals for the ten 
concentrations (0.5--5.0\%), each from a different random 
\isotope[13]{C} configuration.}
\label{ramsey_signals}
\end{figure}

Figure\,\ref{ramsey_signals} shows typical noise-free Ramsey signals for the ten concentrations. The signals decay within a few microseconds, much faster than the Hahn-echo signals, with $T_2^*\sim3$\,\textmu s at natural abundance and decreasing with concentration. While the low-concentration signals show a relatively smooth decay, the signals at higher concentrations exhibit more complex behavior, including oscillations and sign changes caused by the static fields of the few \isotope[13]C nuclei most strongly coupled to the NV. Since these features depend mainly on the positions of a few nearby nuclei rather than on the overall bath, they vary strongly between realizations and carry limited information about the concentration.

Consistent with this, the NN trained on noise-free Ramsey signals alone reached only $\sim$30\,\% accuracy for the ten concentrations (main text). To test whether the Ramsey signals provide complementary information, we trained a two-branch network, in which the Hahn-echo and Ramsey signals of each configuration are processed by separate 1D convolutional branches whose features are concatenated and passed to fully connected layers. This combined network reached $\sim$60\,\%, which does not exceed the accuracy obtained with noise-free Hahn-echo signals alone (62.1\,\%, Sec.\,\ref{sec:simulated_signals}). This indicates that the Ramsey signals probably provide no additional information about the concentration beyond that already contained in the Hahn-echo signals.

\onecolumn
\clearpage
\renewcommand{\refname}{\large References}
\bibliography{NVSPM_2026_updated_.bib}

\end{document}